\documentclass[numbered,strc]{ivt-style/dib}

\usepackage{hyperref}
\usepackage{amsfonts}
\usepackage{tikz}
\usetikzlibrary{positioning, arrows.meta, calc}
\title{Agent-based transport model of Switzerland: A fully automated pipeline based on eqasim and MATSim}
\papertype{STRC Conference Paper 2026}
\headingstitle{Agent-based transport model of Switzerland}

\author{
  
  Abdelkader Dib \\
  CSFM \\
  ETH Zurich \\
  \texttt{dabdelkader@ethz.ch}
  \and
  Aurore Sallard \\
  CSFM \\
  ETH Zurich \\
  \texttt{asallard@ethz.ch}
  \and
  Milos Balac \\
  CSFM \\
  ETH Zurich \\
  \texttt{balacm@ethz.ch}
}

\reportdate{May, 2026}
\titlefigure{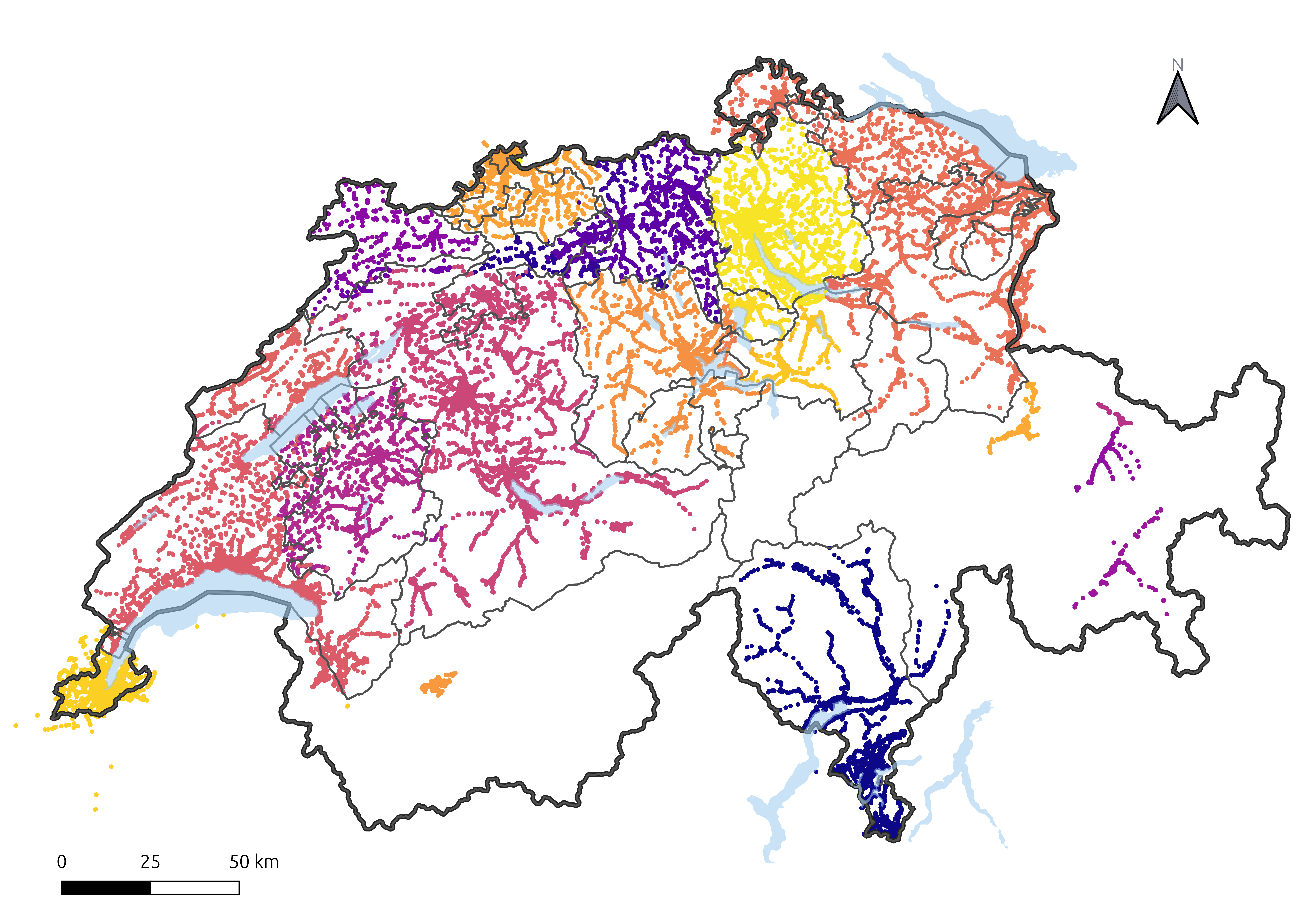}

\abstract{
    In this paper, we present a new open source adaptation of the eqasim pipeline for Switzerland, enabling the generation of a synthetic population and corresponding travel demand, its integration with MATSim, and subsequent calibration procedures to ensure a multi criteria goodness of fit. Building on an earlier implementation, we introduce several major improvements across all stages of the pipeline, including the incorporation of new data sources, enhanced modeling approaches, improved accuracy, forecasting capabilities, and automated calibration.

    In subsequent steps, the developed methodology will be applied to build region specific agent based transport models for Switzerland in collaboration with cantonal authorities, public transport operators, and cities, thereby directly linking state of the art methods with practical planning needs.}


\suggestedCitation{Dib, A., Sallard, A. and Balac, M., 2026. Agent-based transport model of Switzerland: A fully automated pipeline based on eqasim and MATSim. In 26th Swiss Transportation Research Conference, Ascona, Switzerland.}

\begin{document}
\maketitle
\clearpage
% \input{Acknowledgements}
% \tableofcontents
% \listoftables
% \listoffigures
\newpage
%%%%%%%%%%%%%%%%%%%%%%%%%%%%%%%%%%%%%%%%%%%%%%%%%%%%%%%%%%%%%%%%%%%%%%
%
\section{Introduction}

Agent based transport simulations such as Multi Agent Transport Simulation (MATSim, \cite{horni2016multi}) simulate interactions between demand and supply in transport systems at a detailed individual level. Each individual, that is an agent, can follow a predefined schedule or set of instructions, or can act autonomously, enabling the study of complex interactions as well as innovative transport solutions, operational strategies, and policies.

Developing an agent based transport model, in which the core component is an agent based transport simulation, typically consists of constructing both the demand and supply sides of the transport system so that they are representative of the population moving through the study area and the transport services available to serve this demand. On one side, this process consists of creating a synthetic population, that is digital representations of households and individuals characterized by socio demographic attributes and mobility tool ownership variables, as well as daily schedules for each person, including the timing, duration, location, and sequence of activities. It also includes a behavioral model describing how individuals make decisions, such as route choice, mode choice, and in some cases departure time and activity locations. On the other side, the process involves constructing a digital representation of the transport supply, including the road network, public transport services, and other mobility services available in the study area, such as bike sharing or car sharing systems. Finally, the interaction between demand and supply is simulated, and the model is calibrated and validated against observed patterns, such as traffic flows, travel times, and passenger counts.

While various agent based transport simulations exist, such as POLARIS \citep{auld2016polaris} and SimMobility \citep{adnan2016simmobility}, and different approaches to building such models have been proposed, this work adopts the eqasim approach \citep{horl2021synthetic}, which has been extensively used to generate MATSim based models worldwide. Our work builds on previous efforts to develop an agent based model for Switzerland \citep{horl2020dynamic,tchervenkov2022switzerland}, which we largely reimplement using new data sources and modeling approaches. In addition, we develop a fully automated pipeline for generation, calibration, and validation to create and run an agent based transport simulation for the entire country.

The remainder of the paper introduces the data sources, the methodology used to generate the synthetic population and their activity patterns, the transport supply, the behavioral models, the calibration algorithm, and the validation results.
\section{Data sources}

\autoref{tab:data_sources} summarizes the main input datasets used to construct the synthetic population and to estimate the attribute assignment models. The synthetic population is first initialized using \texttt{STATPOP}, which provides the base population. Individual attributes are then assigned sequentially using statistical models trained on external datasets.

Specifically, the employment and student status models are estimated from the Structural Survey. The models for income, driving licence ownership, car ownership, car availability, and public transport subscription are primarily trained using the Swiss Microcensus Transport and Mobility. In addition, two spatial datasets are used to enrich individuals with contextual attributes that serve as inputs to several models, namely the municipality type classification and the \textit{\"OV G\"uteklasse} public transport accessibility classes.

\begin{table}[htbp]
\centering
\caption{Data sources used in the population synthesis}
\label{tab:data_sources}
\small
\renewcommand{\arraystretch}{1.2}
\begin{tabular}{p{3.1cm} p{1.0cm} p{1.0cm} p{2.5cm} p{6.0cm}}
\hline
\textbf{Dataset} & \textbf{Year} & \textbf{Source} & \textbf{Observations} & \textbf{Key variables} \\
\hline
STATPOP (Registererhebung) & 2023 & BFS &  & Base individual and household records; person and household identifiers; age; sex; nationality; municipality, district, and canton identifiers; household linkage and household size. \\

Structural Survey (Strukturerhebung) & 2021--2023 & BFS & ~900,000 & Age; sex; nationality; home location; work and education location; survey weight; employment status; job position; student status. \\

Microcensus Transport and Mobility (Mikrozensus) & 2015, 2021 & BFS & ~55,000 & Mobility-tool ownership; activity-chains; mode-choice decisions \\

Municipality types & 2024 & BFS open data & NA & Municipality-type classification (\texttt{municipality\_type}), recoded into urban-core, urban, suburban, and rural classes. \\

\"OV G\"uteklasse & 2023 & ARE open data & NA & Public-transport accessibility class (\texttt{ovgk}).  \\

A+GQPV (Transalpine and cross-border passenger transport) & 2015, 2021 & BFS & 99,000 in 2015, 108,000 in 2021 & Origin and destination municipalities, main purpose, main mode. \\
\hline
\end{tabular}
\end{table}
\section{Agent-based Model}
\label{sec:abm_overview}

\begin{figure}
    \centering
    \includegraphics[width=\linewidth]{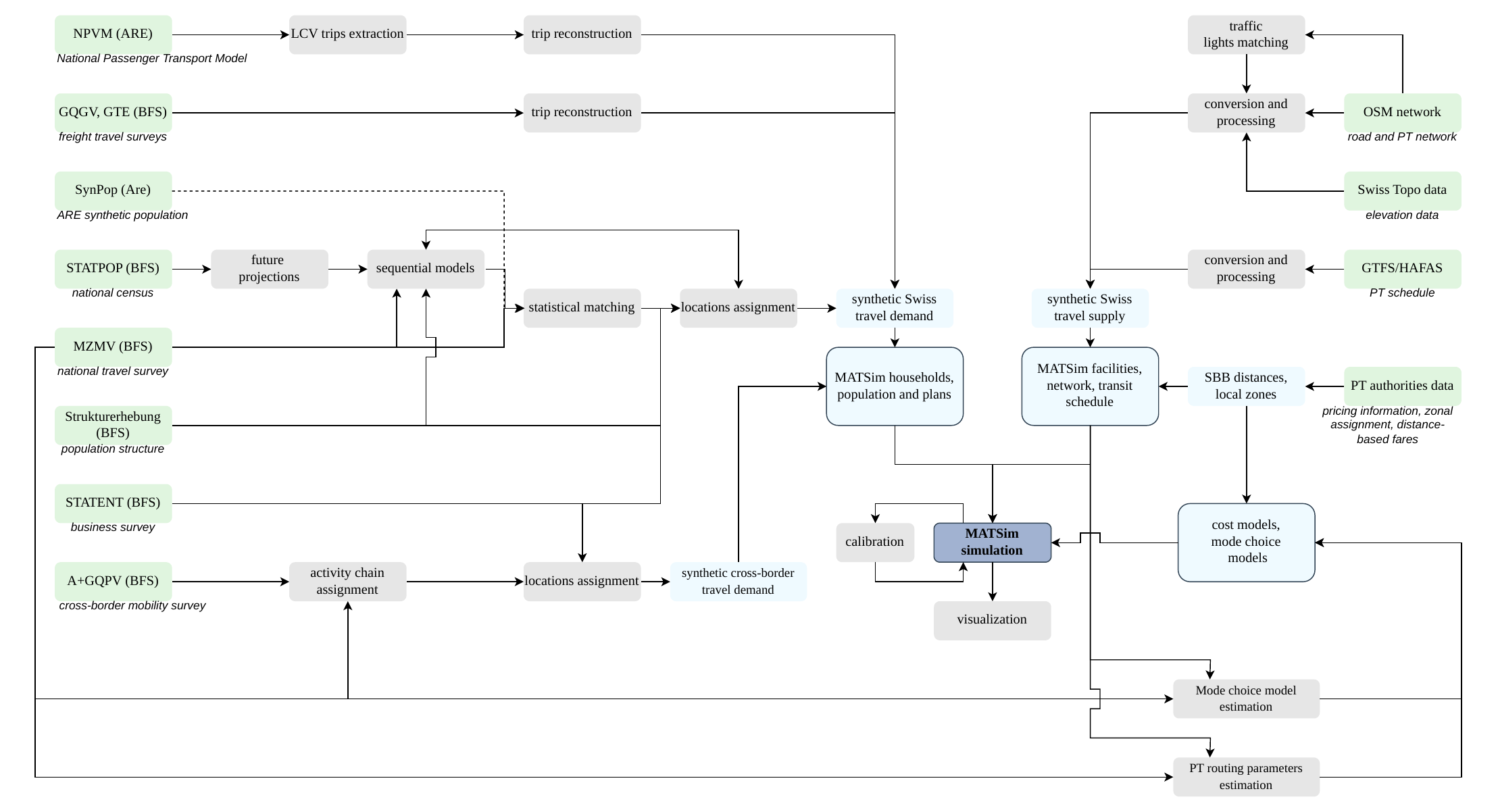}
    \caption{Flow chart representation of the Swiss agent-based model implementation.}
    \label{fig:pipeline}
\end{figure}

The overall workflow for constructing the Swiss agent-based transport model is shown in \autoref{fig:pipeline}. The model consists of two main components: demand and supply. The demand side, based on a synthetic population and activity-based travel scheduling, is described in \autoref{sec:demand}. The supply side covers the transport network infrastructure and the behavioral models that govern mode and route choice, is detailed in \autoref{sec:supply}. The calibration procedure used to align simulated outputs with empirical data is presented in \autoref{sec:calibration}. Finally, model performance and validation results are reported in \autoref{sec:results}.

%%%%%%%%%%%%%%%%%%%%%%%%%%%%%%%%%%%%%%%%%%%%%%%%%%%%%%%%%%%%%%%%%%%%%%
%
\section{Demand Modelling}
\label{sec:demand}

\begin{figure}
    \centering
    \includegraphics[width=0.6\textwidth]{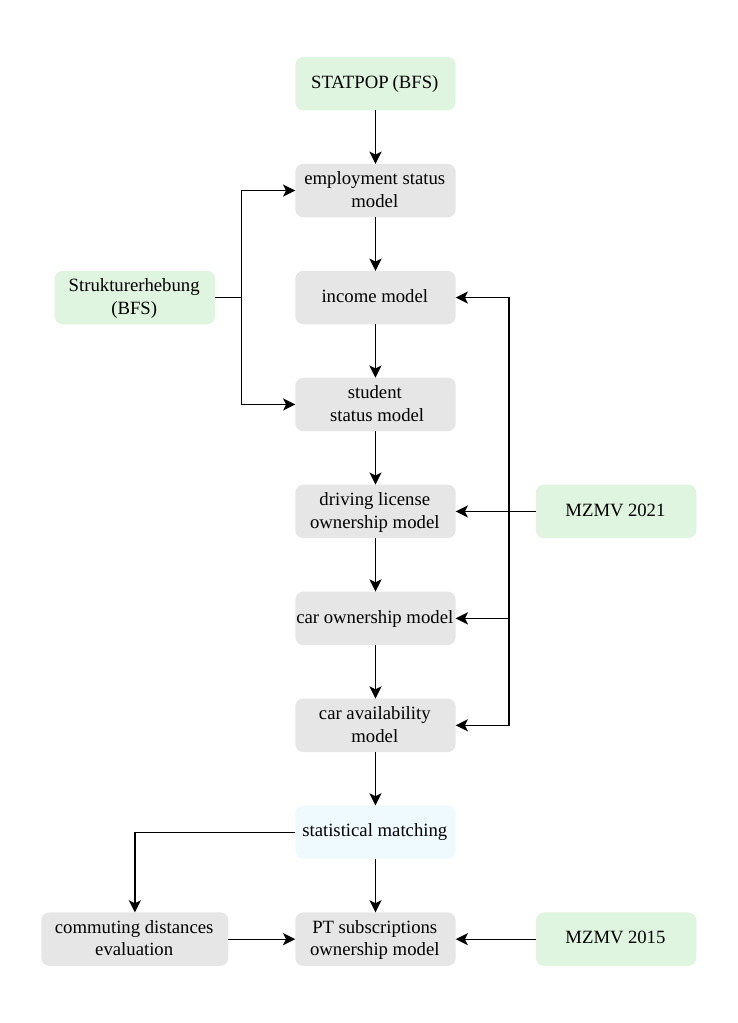}
    \caption{Sequential models to generate socio-demographic and mobility-tool ownership variables in the synthetic population.}
    \label{fig:sequentialmodels}
\end{figure}

STATPOP provides basic information on all individuals living in Switzerland, including age, sex, nationality, marital status, household structure, and precise home location. This information is subsequently enriched with additional socio-demographic characteristics and mobility-tool ownership variables. This is handled using a sequential modelling approach, similar to \cite{hillel2021modelling}, and illustrated in \autoref{fig:sequentialmodels}. 

% \begin{figure}
%     \centering
%     \includegraphics[width=\textwidth]{figures/pipeline/sequential_models_horizontals.drawio.pdf}
%     \caption{Sequential models to generate socio-demographic and mobility-tool ownership variables in the syntehtic population.}
%     \label{fig:sequentialmodels}
% \end{figure}

%\begin{figure}[h]
%  \centering
%  \resizebox{\linewidth}{!}{\input{Dib/sequentialModels.tex}}
%  \caption{Sequential models to generate socio-demographic and mobility-tool ownership variables in the synthetic population}
%  \label{fig:sequentialmodels}
%\end{figure}

We mainly use CatBoost, a gradient boosting algorithm introduced by \cite{prokhorenkova2018catboost}, which is well suited for structured data and demonstrates strong performance in handling categorical variables. CatBoost builds an ensemble of decision trees sequentially, where each new tree corrects the errors made by the previous ones. A key advantage of CatBoost is its ability to handle categorical features directly, reducing the need for extensive preprocessing such as one-hot encoding. It also uses ordered boosting and other techniques to reduce overfitting and improve generalization. Because of its accuracy, robustness, and ease of use, CatBoost is widely applied in classification, regression, ranking, and other predictive modeling tasks, so it perfectly fits to our modeling problem.

After generating the base synthetic population from \texttt{STATPOP}, additional socio-economic and mobility-related attributes are imputed sequentially. Each model is estimated on specific survey data and then applied to the current version of the synthetic population produced by the previous stages. In the implementation, categorical variables are encoded as factors (or dummy variables, depending on the estimator), while numerical variables are retained as continuous covariates. The spatial identifiers \texttt{canton\_id} and, where used, \texttt{district\_id}, serve as contextual variables that capture regional heterogeneity not fully explained by individual- or household-level characteristics alone. This is particularly relevant in Switzerland, where labour-market conditions, education patterns, income structure, car ownership, and public-transport supply vary systematically across administrative regions. \texttt{canton\_id} is therefore used in most models as a robust coarse regional control, while \texttt{district\_id} is only included in models where finer within-canton differences are expected to improve explanatory power and where enough data is available to model those peculiarities.

\subsection{Employment}

Input data:
\begin{itemize}
    \item Structural survey from years 2021, 2022, and 2023
\end{itemize}

Employment is estimated using the structural survey and applied to the initial \texttt{STATPOP} population. The employment variable has three levels: employed, unemployed and economically inactive. Two employment models are estimated: one for youths aged 15--23 and one for adults aged 24 and above. The youth model uses a multiclass CatBoost classifier with the categorical predictors \texttt{sex} and \texttt{canton\_id}, and the numerical predictor \texttt{age}. The adult model also uses a multiclass CatBoost classifier, but with a richer specification consisting of the categorical predictors \texttt{age\_bin}, \texttt{sex}, \texttt{nationality}, \texttt{municipality\_type}, \texttt{district\_id}, and \texttt{canton\_id}, together with the numerical predictor \texttt{age}. The inclusion of \texttt{canton\_id} and \texttt{district\_id} allows the model to capture regional differences in employment structure that are not directly observed through the personal attributes alone. Further, only individuals predicted as currently employed are passed to a second-stage job position model. 

Conditional on being classified as employed, a second model is estimated for \texttt{job\_position}; it uses the \texttt{STATUSINEMPL\_DETAIL} variable from the structural survey to reflect the position in the current job; in the current configuration this is a gradient boosting classifier trained on employed respondents only, using the same adult feature structure. The resulting \texttt{job\_position} variable keeps the survey-based job-position coding. Thus, this stage adds the two attributes \texttt{employed} and \texttt{job\_position} to the synthetic population, while preserving the survey coding used for model estimation.

Output:
\begin{itemize}
    \item Employment variable with the following categories: employed, unemployed, economically inactive persons (e.g., retired, underage)
    \item Job position variable with the following categories (based on the \texttt{STATUSINEMPL\_DETAIL} variable): Self-employed with employees, self-employed without employees, assisting family members, company owners (corporation or LLC) with employees, company owners (corporation or LLC) without employees, directors or executive board members, employees with supervisory responsibility, employees without supervisory responsibility, apprentices in dual vocational education and training, unemployed, economically inactive persons
\end{itemize}

Validation:

\begin{figure}[htbp]
    \centering

    \begin{subfigure}[b]{0.48\textwidth}
        \centering
        \includegraphics[width=\textwidth]{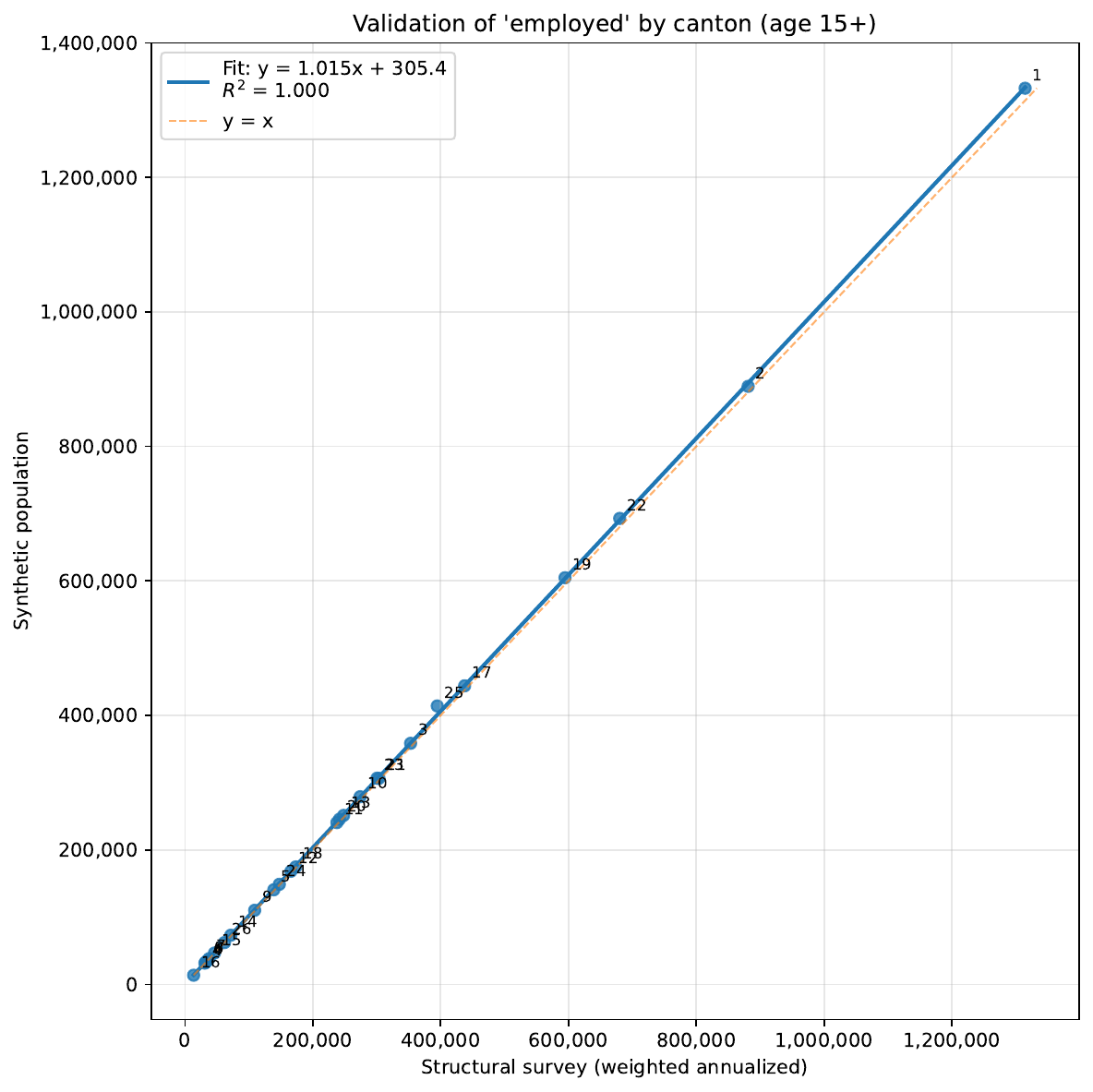}
        \caption{}
        \label{fig:employment_canton}
    \end{subfigure}
    \hfill
    \begin{subfigure}[b]{0.48\textwidth}
        \centering
        \includegraphics[width=\textwidth]{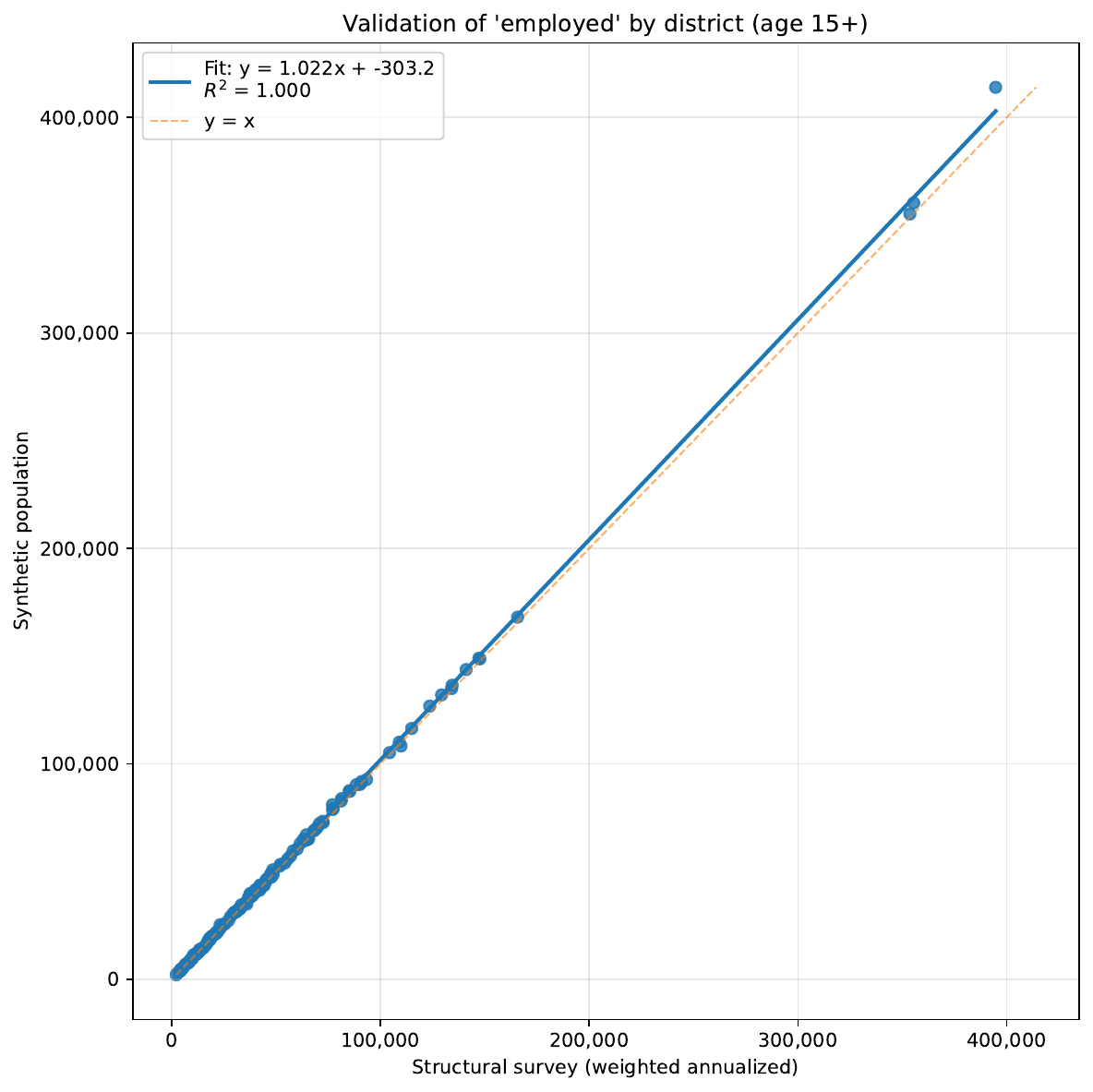}
        \caption{}
        \label{fig:employment_district}
    \end{subfigure}

    \caption{Comparison of the number of employed individuals on cantonal (a) and district (b) levels.}
    \label{fig:employed}
\end{figure}

\subsection{Student status}

Input data:
\begin{itemize}
    \item Structural survey from years 2021, 2022, and 2023
\end{itemize}

Student status is estimated from the structural survey and applied after employment has been assigned. The target variable is \texttt{is\_student}, and the current implementation uses a CatBoost binary classifier. The categorical predictors are \texttt{sex}, \texttt{municipality\_type}, \texttt{employed}, \texttt{district\_id}, and \texttt{canton\_id}, while the numerical predictors are \texttt{age} and \texttt{age\_square}. In substantive terms, \texttt{canton\_id} and \texttt{district\_id} help capture regional variation in educational participation and institutional context beyond individual characteristics. In addition, children younger than 15 are deterministically set to student status in the final population as structural survey does not collect information on individuals younger than 15. However, below that age children are participating in mandatory education.

Output:
\begin{itemize}
    \item Student variable with the following categories: yes, no
\end{itemize}

Validation:

\begin{figure}[htbp]
    \centering

    \begin{subfigure}[b]{0.48\textwidth}
        \centering
        \includegraphics[width=\textwidth]{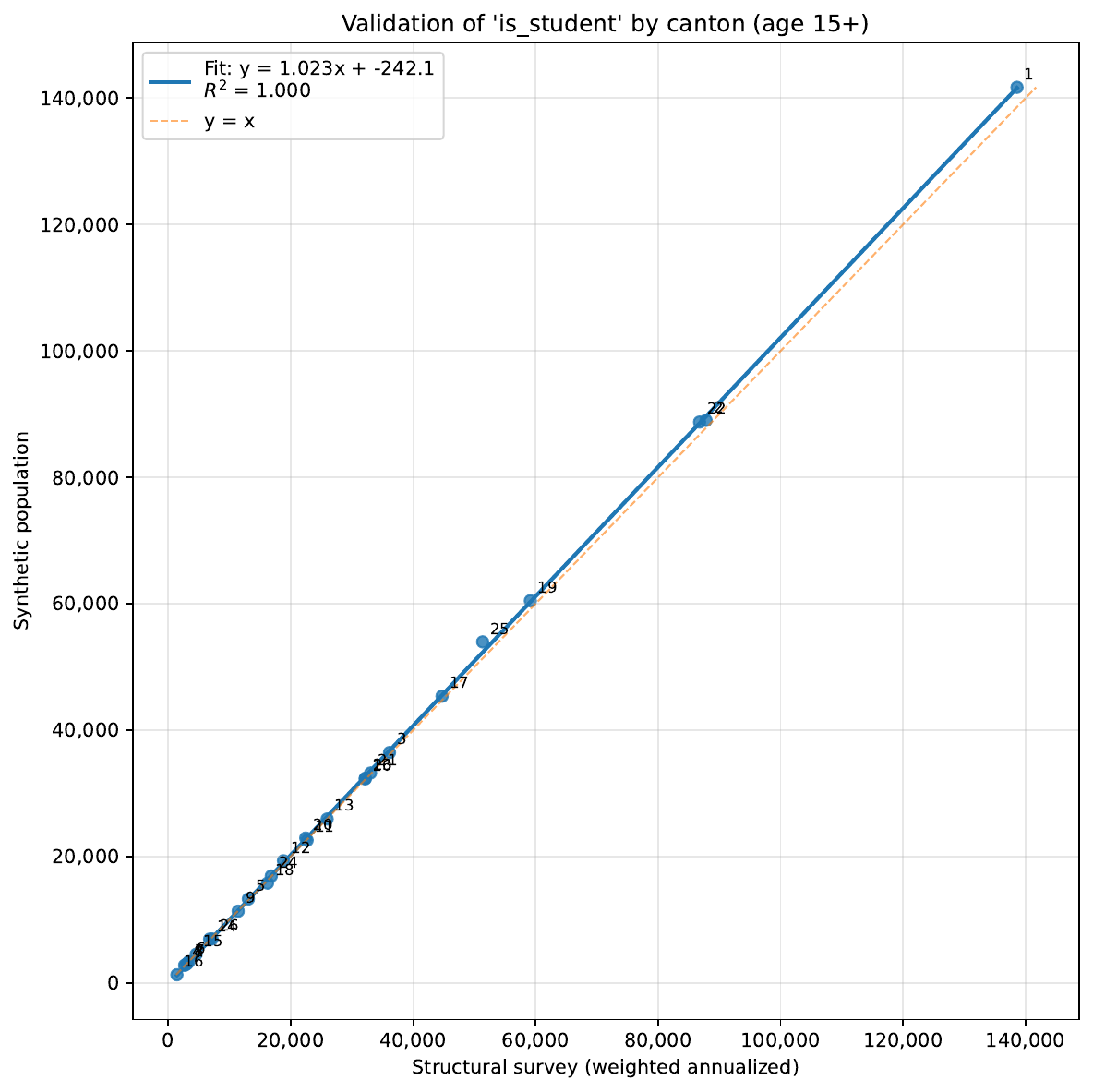}
        \caption{}
        \label{fig:students_canton}
    \end{subfigure}
    \hfill
    \begin{subfigure}[b]{0.48\textwidth}
        \centering
        \includegraphics[width=\textwidth]{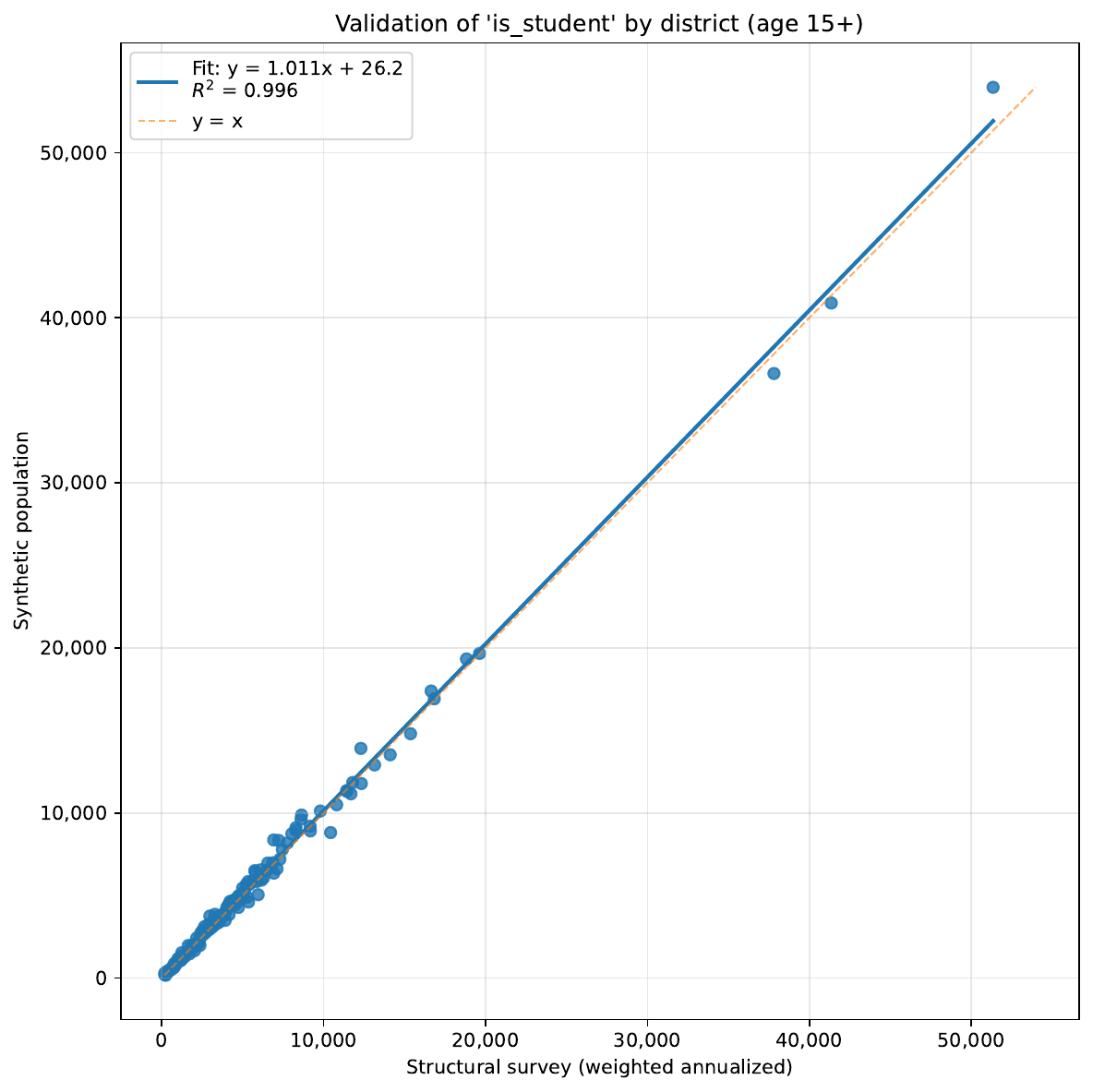}
        \caption{}
        \label{fig:students_district}
    \end{subfigure}

    \caption{Comparison of the number of students on cantonal (a) and district (b) levels.}
    \label{fig:students}
\end{figure}

\subsection{Income}

Input data:
\begin{itemize}
    \item National travel survey from 2021
\end{itemize}

Income is estimated using the Swiss Microcensus from 2021 and applied after the employment stage. Microcensus 2021 interviewed 55,018 individuals, out of those 47,339 are above 18, and out of those 37,786 answered the household income question. 

The \texttt{income\_class}, coded as a categorical variable is estimated using a gradient boosting classifier. The categorical predictors are \texttt{age\_bin}, \texttt{sex}, \texttt{job\_position}, and \texttt{canton\_id}, while the numerical predictors are \texttt{household\_size} and \texttt{N\_adults}. Here, \texttt{canton\_id} acts as a regional control for systematic spatial differences in income composition and economic structure, whereas household size and the number of adults describe the internal composition of the household. 

In the national travel survey only respondents above 18 reported the household income, therefore, a random person above 18 from each household in the synthetic population is sampled to act as a representative of that household (similarly as individuals are chosen for the travel survey). Using characteristics of that sampled person the income is estimated based on the trained model. 

The implementation preserves the discrete income-class coding provided by the national travel survey, after excluding negative and missing values, so that \texttt{income\_class} in the synthetic population takes the same non-negative categorical values as the observed survey target. In other words, the model does not create a continuous income measure, but assigns each household to one of the survey-defined income classes.

Output:
\begin{itemize}
    \item Income variable with the following categories: Income class as defined in the Mikrocensus with the following levels - below CHF 2000,	CHF 2000 to 4000, CHF 4001 to 6000, CHF 6001 to 8000, CHF 8001 to 10000, CHF 10001 to 12000, CHF 12001 to 14000, CHF 14001 to 16000, above CHF 16000
\end{itemize}

\subsection{Driving licence}

Input data:
\begin{itemize}
    \item National travel survey from 2021
\end{itemize}

Driving-licence ownership is estimated from the Swiss Microcensus conducted in 2021. The modelled outcome is the binary indicator, constructed from the survey variables on driving-licence possession.

The current implementation uses a CatBoost binary classifier. Its categorical predictors are \texttt{age\_bin}, \texttt{sex}, \texttt{canton\_id}, \texttt{municipality\_type}, \texttt{marital\_status}, \texttt{ovgk} as defined by ARE and explaining the quality of service of public transport, \texttt{employment\_status}, and \texttt{income\_class}, while the numerical predictors are \texttt{age}, \texttt{age\_square}, \texttt{household\_size}, \texttt{N\_adults}, and \texttt{N\_children\_under\_18}. The inclusion of \texttt{canton\_id} captures broad regional differences in licence holding that may reflect settlement structure and transport context. 

Output:
\begin{itemize}
    \item Driving license variable with the following categories: yes, no.
\end{itemize}

\subsection{Car ownership}

Input data: 
\begin{itemize}
    \item National travel survey from 2021
\end{itemize}

Household car ownership is estimated from the Swiss microcensus using household-level information derived from person and household records, and then applied after the driving-licence stage. The target variable is the household car-count category, coded as \texttt{0}, \texttt{1}, \texttt{2}, and \texttt{3}, where \texttt{3} denotes three or more cars. 

The current implementation uses a multiclass CatBoost classifier. The categorical predictors are \texttt{ovgk}, \texttt{canton\_id}, \texttt{municipality\_type}, and \texttt{presence\_of\_children\_under\_18}; the numerical predictors are \texttt{N\_adults}, \texttt{N\_adults\_30\_64}, \texttt{N\_drivers\_license\_adults}, \texttt{hh\_oldest\_age}, and \texttt{income\_class}. In this model, \texttt{canton\_id} captures regional differences in motorization patterns, while the remaining variables describe household life-cycle stage, driving potential, and economic capacity. 

Output:
\begin{itemize}
    \item Car ownership variable with the following categories: 0, 1, 2, and 3+.
\end{itemize}

\begin{figure}
    \centering
    \includegraphics[width=0.8\linewidth]{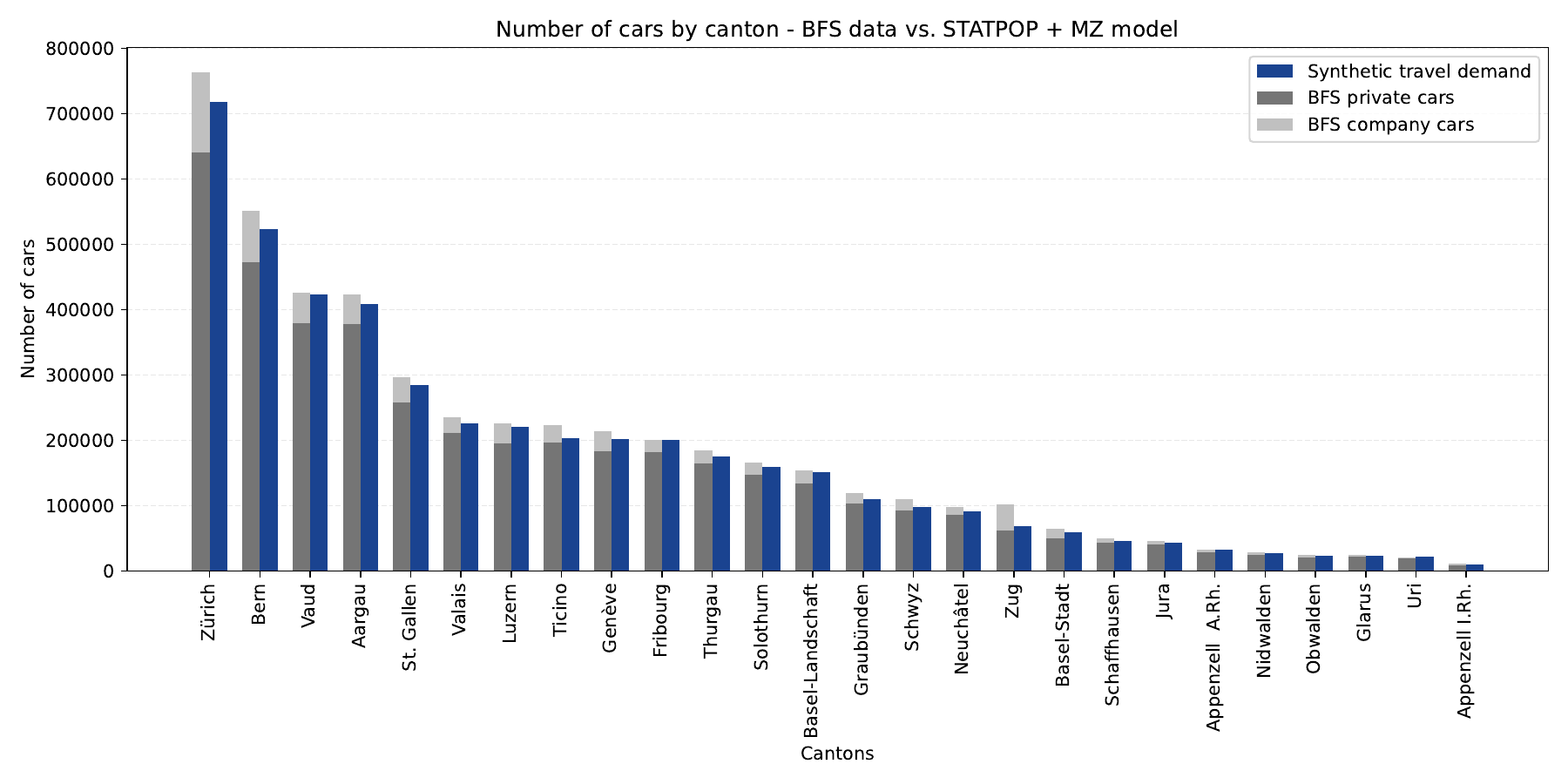}
    \caption{Number of cars owned in each canton}
    \label{fig:carowncanton}
\end{figure}

\begin{figure}
    \centering
    \includegraphics[width=0.8\linewidth]{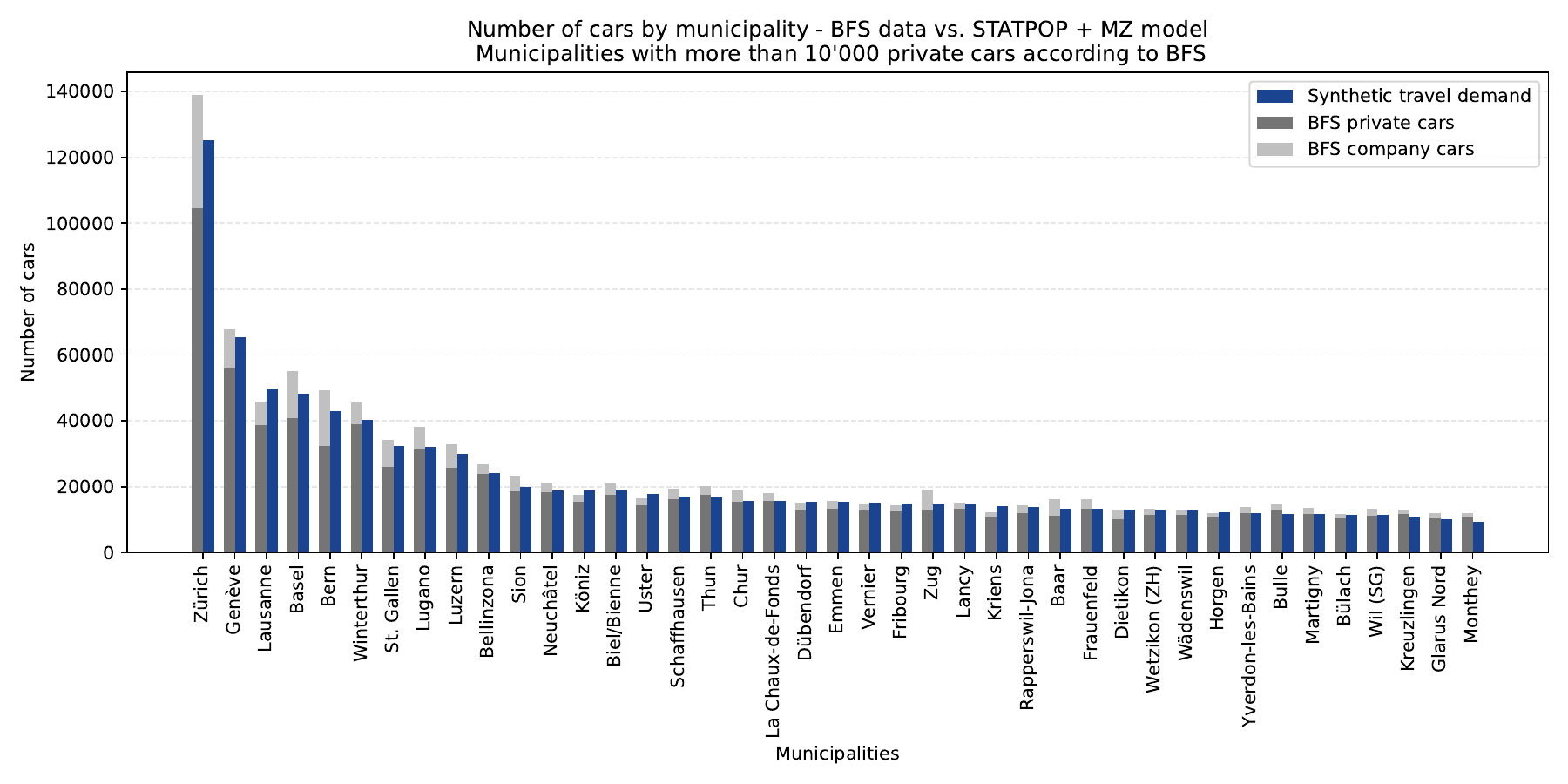}
    \caption{Number of cars owned in each municipality with more than 10,000 private cars.}
    \label{fig:carownmuni}
\end{figure}

Validation:

The car ownership is validated on the cantonal and municipality levels (see \autoref{fig:carowncanton} and \autoref{fig:carownmuni}). The validation data is obtained from BFS and includes both privately and company owned cars on municipality level. As many of the company owned vehicles are also used by private persons for private purposes (see also \cite{tchervenkov2021impact}) we expect that predicted car ownership should fall somewhere in-between privately and the sum of privately and company owned cars.

\subsection{Car availability}

Input data: 
\begin{itemize}
    \item National travel survey from 2021
\end{itemize}

Car availability is modelled at the individual level after car ownership has been assigned. Estimation uses the Swiss microcensus person sample together with household-person records to reconstruct the number of licence holders per household. The target is the binary variable \texttt{car\_availability}, and the statistical model is only estimated for the residual group of adults with a driver's license living in households where cars are scarcer than license holders. 

Before estimation, deterministic rules are applied: persons without a license are assigned no car availability; persons in single-adult households with both a license and at least one car are assigned car availability; and, more generally, availability is set deterministically whenever the number of household cars is at least as large as the number of driver's license holders. For the remaining cases, the current implementation estimates a CatBoost binary classifier with the categorical predictors \texttt{age\_bin}, \texttt{sex}, \texttt{canton\_id}, \texttt{municipality\_type}, \texttt{marital\_status}, and \texttt{employment\_status}, and the numerical predictors \texttt{age}, \texttt{age\_sq}, and \texttt{cars\_shortage}. Here, \texttt{canton\_id} captures broad regional differences in mobility context, while \texttt{cars\_shortage} directly measures the within-household competition for access to a vehicle. 

Output:
\begin{itemize}
    \item Car availability variable with two categories: no, yes.
\end{itemize}

\subsection{PT subscriptions}

Input data:
\begin{itemize}
    \item National travel survey from 2015 (due to 2021 subscription data being substantially affected by Covid-19)
\end{itemize}
Public-transport subscription type is estimated from the Swiss microcensus person sample and applied to the enriched synthetic population after the preceding mobility-related stages. The target variable is a five-class subscription indicator constructed directly from the survey subscription fields: no subscription, GA subscription, regional subscription only, Halbtax (half-fare) subscription only, and combined Halbtax plus regional subscription. Junior subscriptions for persons younger than 16 are folded into the GA class, while route-based subscriptions (\texttt{strecke}) are combined with regional subscriptions (\texttt{verbund}) before building the target variable. The implementation restricts the estimation sample to respondents observed on workdays because commute information is used as an explanatory variable. 

Two age-specific multiclass CatBoost classifiers are estimated: one for ages 6--15 and one for ages 16 and above. For ages 6--15, the categorical predictors are \texttt{age\_bin}, \texttt{sex}, \texttt{canton\_id}, \texttt{municipality\_type}, \texttt{ovgk}, and \texttt{commute\_class}, and the numerical predictor is \texttt{age}. For ages 16 and above, the categorical predictors are \texttt{age\_bin}, \texttt{sex}, \texttt{canton\_id}, \texttt{municipality\_type}, \texttt{ovgk}, \texttt{employment\_status}, \texttt{car\_ownership}, and \texttt{car\_availability}, while the numerical predictors are \texttt{age} and \texttt{commute\_km}. In this context, \texttt{canton\_id} captures regional attitudes towards public transit. 

Output:
\begin{itemize}
    \item Public transport subscription variable with the following categories: no subscription, GA subscription, regional subscription only, Halbtax subscription only, and combined Halbtax plus regional subscription.
    
\end{itemize}

\subsection{Work Location Assignment}
\label{sec:work-location-assignment}

Each employed synthetic agent generated in the previous stages is not yet assigned a work location. Enterprise level data are obtained from \texttt{STATENT}, including geospatial coordinates and the number of employees per establishment.

In this stage, each employed agent is assigned a workplace location. We distinguish three work regimes consistent with the Structural Survey: (i) work at a fixed workplace, (ii) work at varying locations, and (iii) work from home. The assignment procedure aims to reproduce observed commuting patterns and workplace distributions while respecting enterprise employment capacities.

\subsubsection{Work Regime Classification}

Each employed agent is first assigned to one of the three work regimes. Using the survey variable \texttt{STARTWORK}, we estimate two probabilities from the Structural Survey: the probability of working at varying locations and the probability of working remotely. These probabilities are conditioned on a set of individual attributes, namely home municipality, canton, sex, age, nationality, and job position.

To ensure statistical robustness, especially for sparsely populated subgroups, we apply a hierarchical estimation procedure. This procedure begins with aggregated strata and progressively refines estimates toward more detailed attribute combinations when sufficient observations are available. As a result, agents in well-represented subgroups receive disaggregate probabilities, while agents in sparse subgroups are assigned more stable, aggregated estimates.

Let $i$ denote an agent, and let $r \in \{\mathrm{mov}, \mathrm{rem}\}$ denote the work regimes corresponding to mobile work and remote work, respectively. The assignment is performed sequentially. First, a Bernoulli draw with probability $p_i^{\mathrm{mov}}$ determines whether agent $i$ is classified as a mobile worker. Conditional on not being classified as mobile, a second independent Bernoulli draw with probability $p_i^{\mathrm{rem}}$ determines whether the agent is assigned to remote work. Agents not selected in either step are classified as fixed-workplace workers.

\subsubsection{Remote Workers}

For agents classified as remote workers, the work location is defined to be identical to the home location. Consequently, their commuting distance is zero.

\subsubsection{Fixed and Mobile Workers}

Agents assigned to fixed workplaces and those with variable workplace locations follow the same two step assignment mechanism: (i) destination zone selection and (ii) enterprise sampling. The two groups are treated separately through distinct origin-destination (OD) matrices estimated from the corresponding subsets of the Structural Survey. For agents with variable workplace locations, only the primary workplace is assigned at this stage. Secondary work locations, if applicable, are assigned in a subsequent stage within the secondary location assignment procedure.

\paragraph{Destination-zone selection}
% \subsubsubsectiontoc{Destination-zone selection}

For each worker category $q \in \{\mathrm{fix}, \mathrm{mov}\}$ and each demographic segment $k$ (defined by sex and age), we estimate a zonal OD matrix from weighted survey data. Thus, a distinct OD matrix is obtained for every pair $(q,k)$. Let $o$ denote the origin (home) zone and $d$ the destination (work) zone. The probability that an individual in category $q$ and segment $k$ commutes from zone $o$ to zone $d$ is given by
\begin{equation}
\label{eq:od_probability_section_revised}
\Pi_{o,d}^{k,q} =
\frac{\displaystyle\sum_{j \in \mathcal{S}_{o,d}^{k,q}} w_j}
{\displaystyle\sum_{\tilde{d} \in \mathcal{D}} \sum_{j \in \mathcal{S}_{o,\tilde{d}}^{k,q}} w_j},
\end{equation}

where $\mathcal{S}_{o,d}^{k,q}$ denotes the set of survey respondents with origin $o$, destination $d$, category $q$, and segment $k$, $w_j$ is the survey weight associated with respondent $j$, and $\mathcal{D}$ is the set of all destination zones.

Let $N_o^{k,q}$ denote the number of synthetic agents in category $q$ and segment $k$ residing in zone $o$. The expected number of agents assigned to each OD pair $(o,d)$ is then
\begin{equation}
\label{eq:zone_budget_revised}
B_{o,d}^{k,q} = N_o^{k,q} \cdot \Pi_{o,d}^{k,q}.
\end{equation}

Since $B_{o,d}^{k,q}$ must be integer-valued, we apply a deterministic rounding procedure such that
\begin{equation}
\label{eq:zone_budget_sum_revised}
\sum_d B_{o,d}^{k,q} = N_o^{k,q}.
\end{equation}

\paragraph{Enterprise sampling.}

Given the expected OD counts ($B_{o,d}^{k,q}$), each agent is assigned to a specific enterprise located in an admissible destination zone. For an agent $i$ belonging to origin zone $o$, segment $k$, and worker category $q$, the set of admissible destination zones is defined as
\begin{equation}
\mathcal{D}_i = \left\{ d \in \mathcal{D} \;:\; B_{o,d}^{k,q} > 0 \right\},
\end{equation}

i.e., the set of zones for which the remaining OD allocation is strictly positive.

Let $e$ denote an enterprise, $z(e)$ its location zone, and $C_e$ its residual employment capacity, defined as the difference between its total number of employees and the number of agents already assigned to it. The set of candidate enterprises for agent $i$ is then
\begin{equation}
\mathcal{E}_i = \left\{ e \;:\; z(e) \in \mathcal{D}_i \right\}.
\end{equation}

For an agent $i$, the sampling weight associated with enterprise $e \in \mathcal{E}_i$ is defined as
\begin{equation}
\label{eq:enterprise_weight_revised}
u_{i,e} = C_e \cdot \psi_{i,e},
\end{equation}

where $\psi_{i,e}$ is an accessibility preference factor. This factor captures the interaction between the agent’s transport resources and the accessibility of the enterprise location. Specifically, $\psi_{i,e}$ takes a neutral value for agents with car availability, and depends on the public transport accessibility (ovgk) for agents with no car availability.

The probability that agent $i$ is assigned to enterprise $e \in \mathcal{E}_i$ is then given by
\begin{equation}
\label{eq:enterprise_prob_revised}
\Pr(e \mid i) =
\frac{u_{i,e}}{\displaystyle\sum_{e' \in \mathcal{E}_i} u_{i,e'}}.
\end{equation}

This probability is then used to sample an enterprise for each agent.

\paragraph{State update.}

After each assignment, both enterprise capacities and OD counts are updated to ensure internal consistency. If agent $i$ is assigned to enterprise $e_i^\star$, the residual capacity is updated as
\begin{equation}
\label{eq:capacity_update_revised}
C_{e_i^\star} \leftarrow \max\left( C_{e_i^\star} - \Delta, \quad \epsilon \cdot C_{e_i^\star}^0 \right),
\end{equation}

where $C_{e_i^\star}^0$ is the initial capacity of enterprise $e_i^\star$, $\Delta$ denotes the number of real individuals represented by a single synthetic agent (accounting for downsampling), and $\epsilon > 0$ is a small parameter preventing numerical depletion of capacities.

Simultaneously, the corresponding OD allocation is updated as
\begin{equation}
B_{o,d}^{k,q} \leftarrow B_{o,d}^{k,q} - 1.
\end{equation}

\medskip

This procedure assigns a work location to each employed agent while explicitly distinguishing between work regimes. It preserves both the spatial structure of commuting flows and the distribution of employment across enterprises.

\subsubsection{Validation}
% \subsubsubsectiontoc{Validation}
\label{subsubsec:workValidation}

\begin{figure}[h]
    \centering
    \begin{subfigure}[b]{0.48\linewidth}
        \centering
        \includegraphics[width=\linewidth]{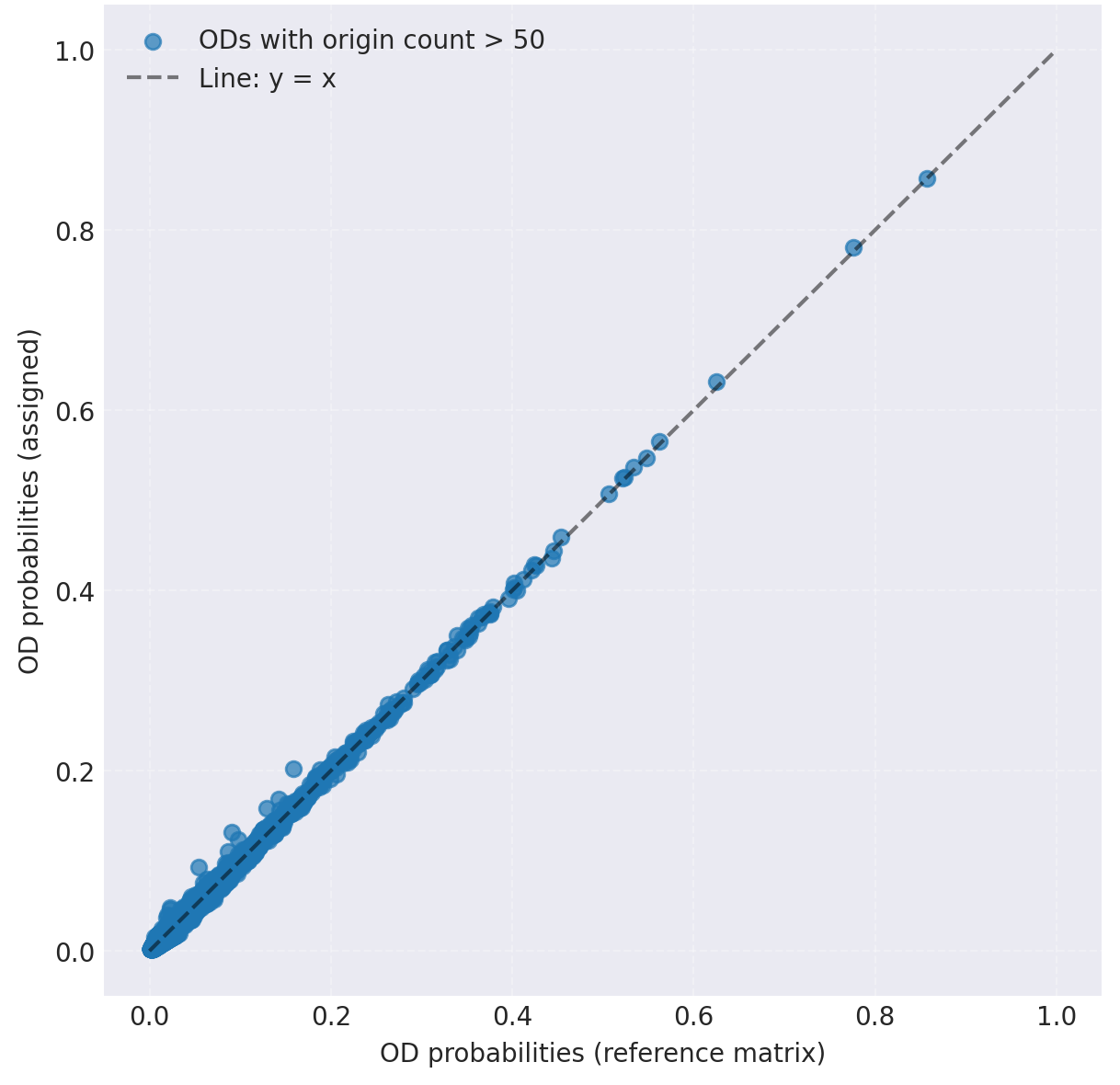}
        \caption{Male agents under 35 years}
        \label{fig:workFixMale}
    \end{subfigure}
    \hfill
    \begin{subfigure}[b]{0.48\linewidth}
        \centering
        \includegraphics[width=\linewidth]{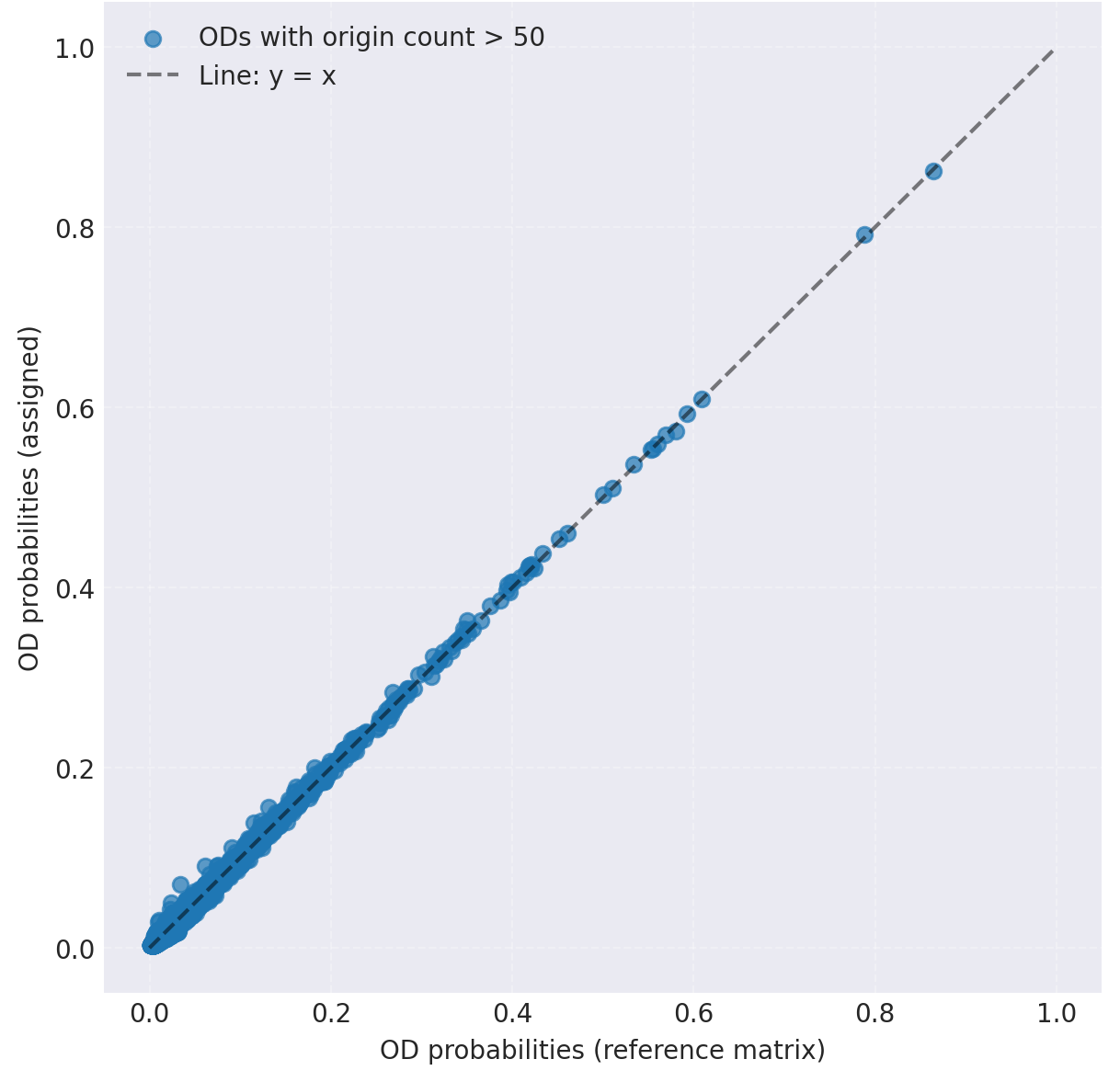}
        \caption{Female agents under 35 years}
        \label{fig:workFixFemale}
    \end{subfigure}
    \caption{Comparison of OD probabilities (each point represents one OD pair) between the Structural Survey reference data and the synthetic population after work location assignment.}
    \label{fig:workFixODs}
\end{figure}

For validation, \autoref{fig:workFixMale} and~\autoref{fig:workFixFemale} compare OD probabilities derived from the Structural Survey with those generated by the synthetic population following work location assignment. The OD distributions are preserved across all demographic categories. Minor dispersion remains, becoming more pronounced when aggregating across all pairs; this reflects inevitable inconsistencies arising from the integration of multiple data sources. Specifically, slight imbalances in agent counts across subcategories or regions can introduce small deviations in the aggregated distributions.

\begin{figure}[h]
    \centering
    \includegraphics[width=0.4\linewidth]{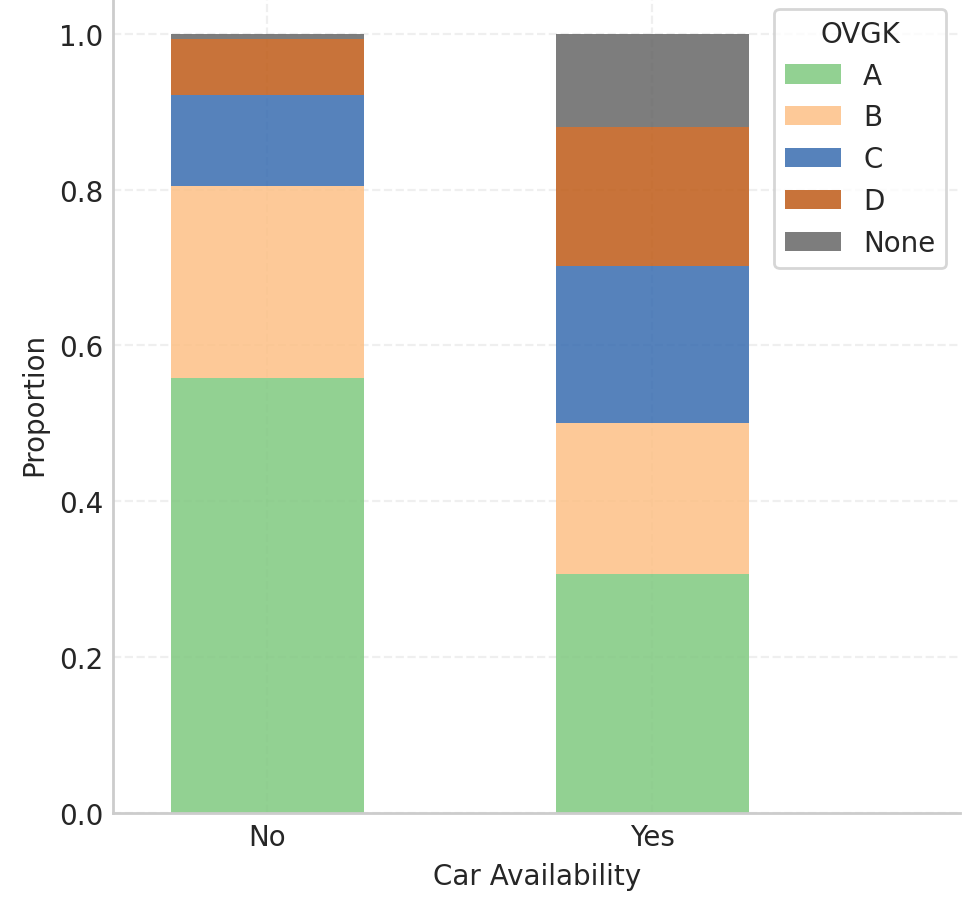}
    \caption{Distribution of ovgk of assigned work locations, stratified by agent car availability.}
    \label{fig:workOvgk}
\end{figure}

\autoref{fig:workOvgk} further validates the assignment logic by plotting the ovgk of assigned work locations against agents' car availability status. The results confirm that agents without car access are systematically assigned to workplaces with higher public transport connectivity.

\subsection{Statistical Matching}

After imputing the socio-demographic, mobility-related attributes and work locations described above, each synthetic person population is linked to an observed donor record from the Swiss microcensus using statistical matching \cite{muller2014using}. The objective of this step is to transfer behaviourally rich survey information, such as observed daily activity chains, from real microcensus respondents to synthetic individuals with similar socio-demographic and mobility characteristics. In the implementation, this is done as a weighted hot-deck procedure in which each synthetic person is assigned one microcensus donor. Donor selection is probabilistic and uses the survey expansion weights, so that respondents with larger microcensus weights are more likely to be selected. 

\begin{figure}[htbp]
    \centering
    \includegraphics[width=0.8\linewidth]{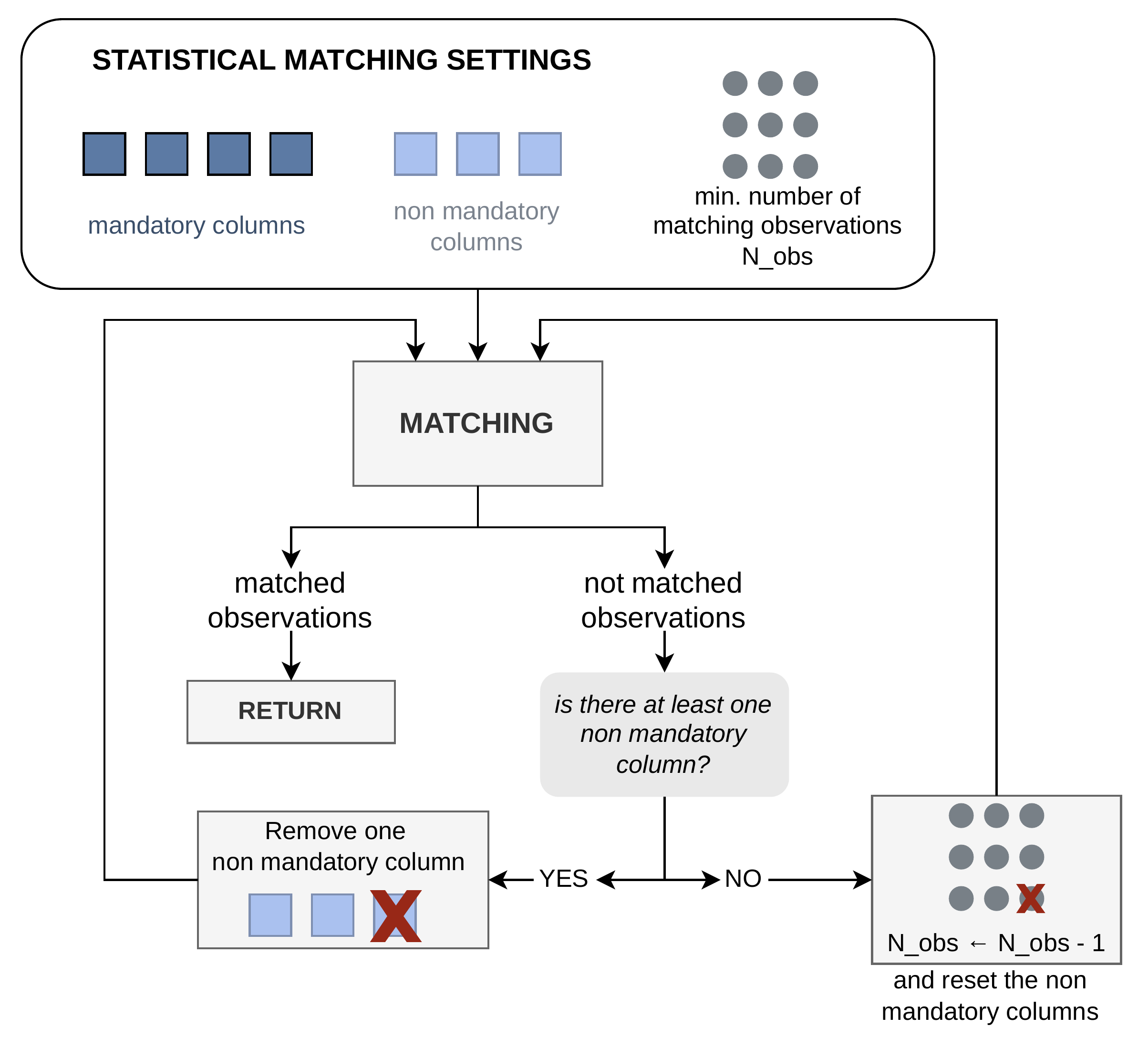}
    \caption{Graphical representation of the statistical matching algorithm implementation.}
    \label{fig:statisticalmatching}
\end{figure}

In our work we expand the basic matching approach as a recursive statistical matching algorithm. For a given target population and donor pool, the procedure first attempts matching on a full ordered set of attributes. If the corresponding donor cell contains fewer than a minimum number of observations, the algorithm progressively relaxes the matching level by reducing the number of enforced dimensions. At the same time, the minimum donor-cell size is recursively reduced, starting from 20 observations and decreasing stepwise until a feasible match is found. Once the threshold reaches one observation, the mandatory-column restriction is dropped and all remaining persons are assigned using the best available reduced match. This structure ensures that the most important attributes are preserved whenever possible, while still allowing all matchable persons to receive a donor (see also \autoref{fig:statisticalmatching}).

The donor pool is first filtered by scenario day. Depending on the configuration, the source sample can be restricted to workdays, weekends, or a specific weekday. The synthetic population is then harmonised to the microcensus by constructing common matching variables. In particular, an \texttt{employment\_status} variable is derived from the previously imputed employment and student attributes, distinguishing non-employed persons, employed persons, students, and employed students. 

Person-level matching is then performed separately for three age groups: children below age 15, youths aged 15--23, and adults aged 24 and above. For each group, the donor pool is filtered to the same age range before matching. This age-band-specific design reflects the fact that different characteristics are informative at different life stages and helps prevent implausible donor transfers across strongly different age groups. 

For children below age 15, the matching variables are \texttt{age\_class}, \texttt{sex}, \texttt{ovgk}, \texttt{sp\_region}, and \texttt{canton\_id}. The mandatory variables are \texttt{age\_class}, \texttt{sex}, \texttt{ovgk}, and \texttt{sp\_region}, while \texttt{canton\_id} is used as an additional refinement variable when sufficient donor observations are available. 

For youths aged 15--23, matching is based on \texttt{age\_class}, \texttt{sex}, \texttt{ovgk}, \texttt{employment\_status}, \texttt{car\_availability}, \texttt{sp\_region}, \texttt{commute\_distance} and \texttt{canton\_id}. The mandatory part of the matching vector consists of all these variables except \texttt{canton\_id}. This means that age, sex, PT accessibility, employment/student status, car access, and broad spatial region are prioritised, while canton is used to refine the match when donor availability permits. 

For adults aged 24 and above, the matching variables are \texttt{age\_class}, \texttt{sex}, \texttt{car\_availability}, \texttt{employment\_status}, \texttt{ovgk}, \texttt{N\_children\_under\_12}, \texttt{sp\_region}, \texttt{commute\_distance}, and \texttt{canton\_id}. The first eight variables are treated as mandatory, while \texttt{canton\_id} again serves as a non-mandatory refinement dimension. In substantive terms, this means that the matching primarily preserves life stage, gender, car access, labour-market or student status, PT accessibility, family context, and broad spatial region, while canton-specific differentiation is retained where possible without over-fragmenting the donor pool. 

Within each feasible donor cell, one donor is selected by weighted random sampling. The implementation computes the cumulative distribution of donor weights and draws one donor using a uniform random number, so that the same donor may be assigned to multiple synthetic persons, but with probability proportional to the survey expansion weight. 

Finally, all individuals below below microcensus threshold age (6 years old) are assigned simple stay at home activity chain.

\begin{figure}[h]
    \centering
    \begin{subfigure}[b]{0.48\linewidth}
        \centering
        \includegraphics[width=\linewidth]{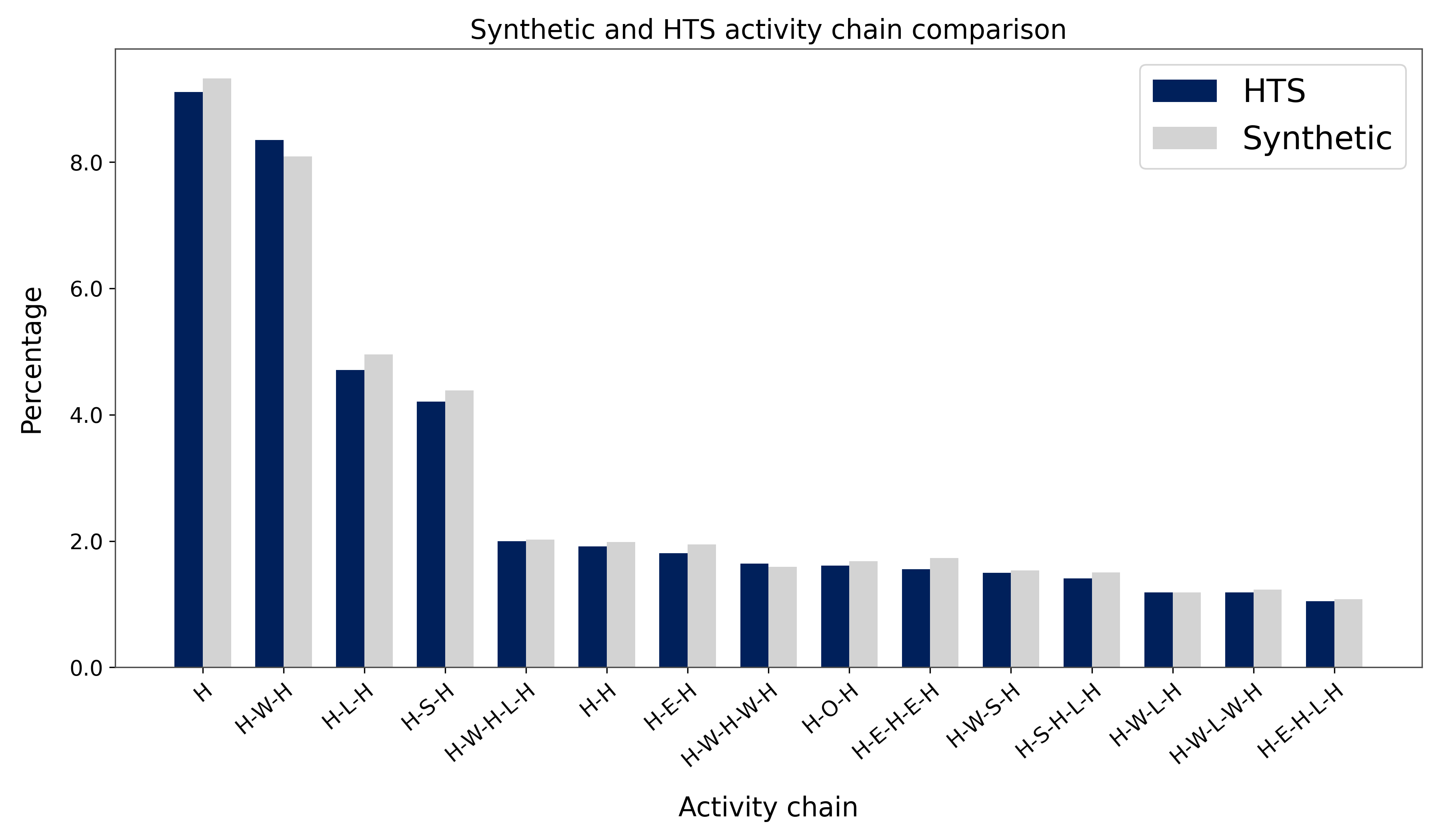}
        \caption{Activity chain distribution for the entire Swiss population}
        \label{fig:actChainOverall}
    \end{subfigure}
    \hfill
    \begin{subfigure}[b]{0.48\linewidth}
        \centering
        \includegraphics[width=\linewidth]{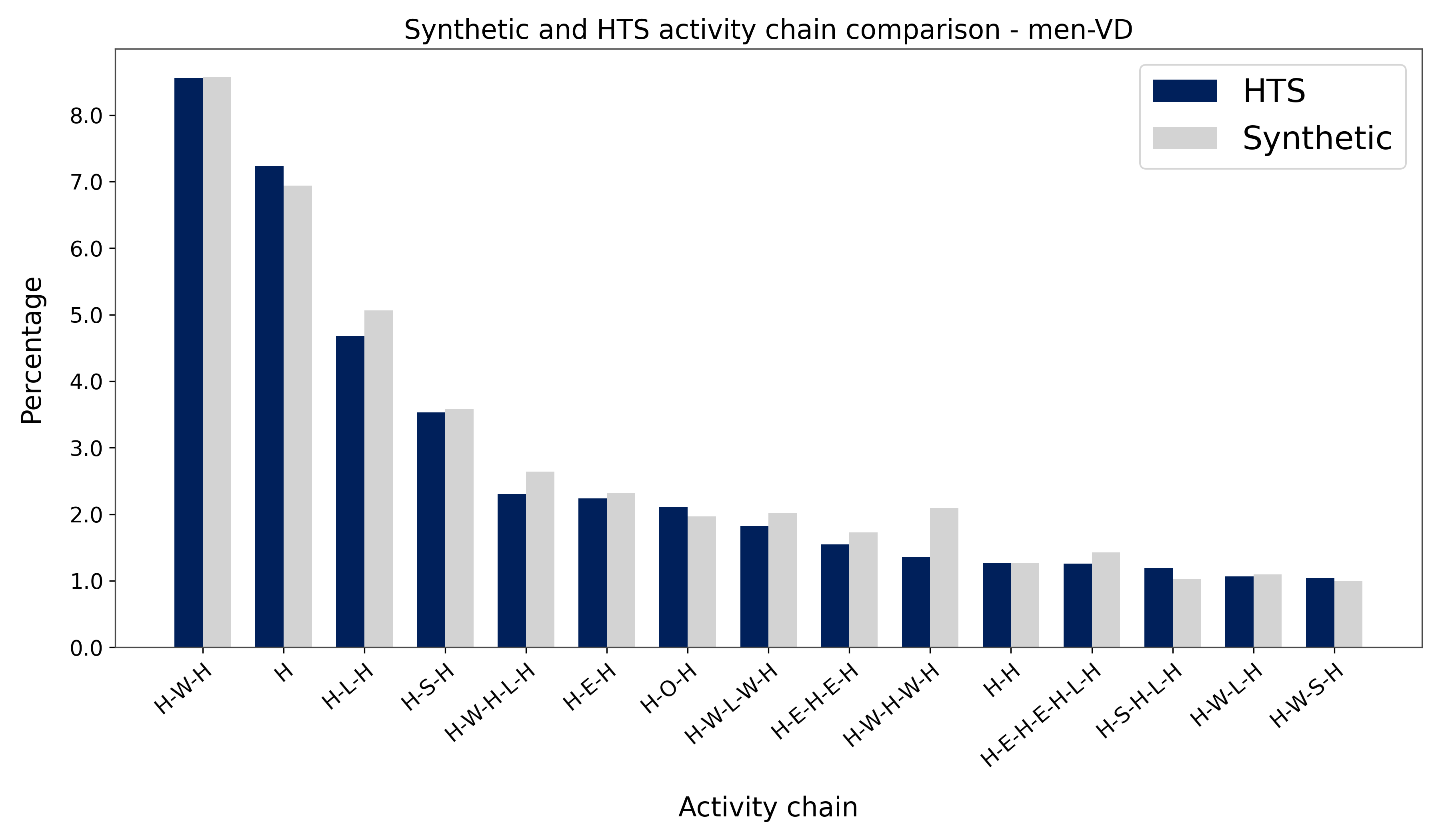}
        \caption{Activity chain distribution for men in the canton of Vaud}
        \label{fig:actiChainMenVaud}
    \end{subfigure}
    \caption{Comparison of activity chain distributions between the synthetic population and the Microcensus 2015.}
    \label{fig:actChains}
\end{figure}

The results presented in \autoref{fig:actChains} demonstrate that the proposed matching procedure successfully reproduces the distribution of activity chains observed in the data. Both at the national level and for specific population subgroups, such as men in the canton of Vaud, the synthetic population closely aligns with the empirical distributions derived from the Microcensus 2015. This indicates that the method captures not only aggregate patterns but also more disaggregated behavioral structures, resulting in a realistic representation of daily activity sequences, although, as expected, discrepancies become more pronounced at finer levels of disaggregation.

\subsection{Education Location Assignment}

Education locations are assigned to synthetic agents who are students using \texttt{STATENT}, which provides georeferenced educational facilities classified by level (kindergarten, primary, secondary, and tertiary). Each agent is first matched to a subset of facilities based on age. A spatial candidate set is then constructed using a k-d tree to retrieve the nearest establishments relative to the agent's home location, with the number of candidates depending on the education level.

Assignment probabilities are computed as a combination of a distance based Gaussian weight, calibrated using observed commuting distances from the Microcensus 2015, and a capacity weight proportional to the size of the educational facility. The final education location is then sampled from this probability distribution using multinomial sampling.

\subsection{Secondary Location Assignment}

Secondary activity locations (e.g. shopping, leisure) are assigned following the relaxation--discretization algorithm of \citet{horl2023relaxation}, which iteratively samples trip distances from empirical distributions, solves a chain relaxation problem to place activity locations in continuous space, and then discretizes them onto a candidate set of real destinations.

Two modifications are introduced with respect to the original method. First, we account for public transport accessibility using the ovgk classification. For agents without car availability, secondary locations are restricted to destinations classified in categories A, B, C, or D, reflecting the constraint that car-free travellers are more likely to reach only destinations with adequate public transport access. Second, rather than always selecting the single nearest destination candidate during discretization, we draw from the $N$ nearest candidates with probability proportional to the number of employees at each destination, introducing a gravity-like preference for larger activity sites while preserving spatial realism.
\subsection{Population Downsampling}

Agent-based transport simulations such as MATSim are computationally demanding, and it is common practice to run simulations on a representative sample of the full synthetic population~\citep{llorca2019effects}. The simplest approach is uniform random sampling, which selects a fixed fraction $p$ of households independently at random. While straightforward, random sampling does not guarantee that the sampled population faithfully reproduces the sociodemographic distributions of the full population, particularly for small spatial units such as municipalities, where deviations in the population size, shares of employed people, car owners, or specific age groups can be pronounced.

To address this limitation, we introduce a balanced downsampling procedure that explicitly minimises the discrepancy between the sampled and full population across a set of key sociodemographic attributes. The population is first partitioned by spatial zone. In our case, the zone can be a municipality, a quarter, or a NUTS region, depending on the available spatial resolution. Within each zone, the target number of households $K_z$ is determined using the largest-remainder method applied to the total zone household count $N_z$, ensuring that $K_z$ equals exactly $p \cdot N_z$ up to integer rounding.

Household selection within each zone $z$ is formulated as an independent combinatorial optimisation problem. Each household $i$ is described by a vector $\mathbf{b}_i$ that counts, for each sociodemographic attribute (sex, age class, car availability, employment status, student status, driving licence, income class, and ovgk), how many persons in the household belong to each category of that attribute. For each zone $z$ separately, the following objective is minimised over all possible subsets of $K_z$ households:
\begin{equation}
    \mathcal{L}_z = \frac{(n_{\mathrm{sel},z} - \hat{n}_z)^2}{\max(1,\,\hat{n}_z^2)}
    + \frac{1}{\sum_c w_c} \sum_{c=1}^{C} \frac{w_c}{|\mathcal{C}_c|}
      \sum_{k \in \mathcal{C}_c} \frac{\left(s_{k,z} - \hat{s}_{k,z}\right)^2}{\max(1,\,\hat{s}_{k,z}^2)},
\end{equation}

\noindent where $n_{\mathrm{sel},z}$ and $\hat{n}_z$ are the number of persons in the selected sample and the target for zone $z$, respectively. For each attribute $c$ (with weight $w_c$), $\mathcal{C}_c$ is the set of categories of that attribute (e.g., \emph{employed} and \emph{not employed} for employment status), $s_{k,z}$ is the count of persons in category $k$ among the selected households in zone $z$, and $\hat{s}_{k,z}$ is the corresponding target count, obtained by scaling the zone total for that category by $p$. Each squared term is normalised by the squared target to make errors comparable across attributes of different magnitudes.

The optimisation is solved by simulated annealing with multiple random restarts. At each iteration, one selected household is swapped with one non-selected household, and the change $\Delta\mathcal{L}$ in the objective is evaluated. The swap is always accepted if $\Delta\mathcal{L} \leq 0$. If the swap worsens the objective ($\Delta\mathcal{L} > 0$), it is still accepted with probability $\exp(-\Delta\mathcal{L}/T)$, where $T$ is a temperature parameter that decreases linearly from a small positive value to zero over the course of the iterations. This stochastic acceptance allows the algorithm to escape local minima early in the search, while converging to a near-optimal solution as $T \to 0$. The best solution found across all restarts is retained.

\begin{figure}[htbp]
    \centering
    \includegraphics[width=0.9\linewidth]{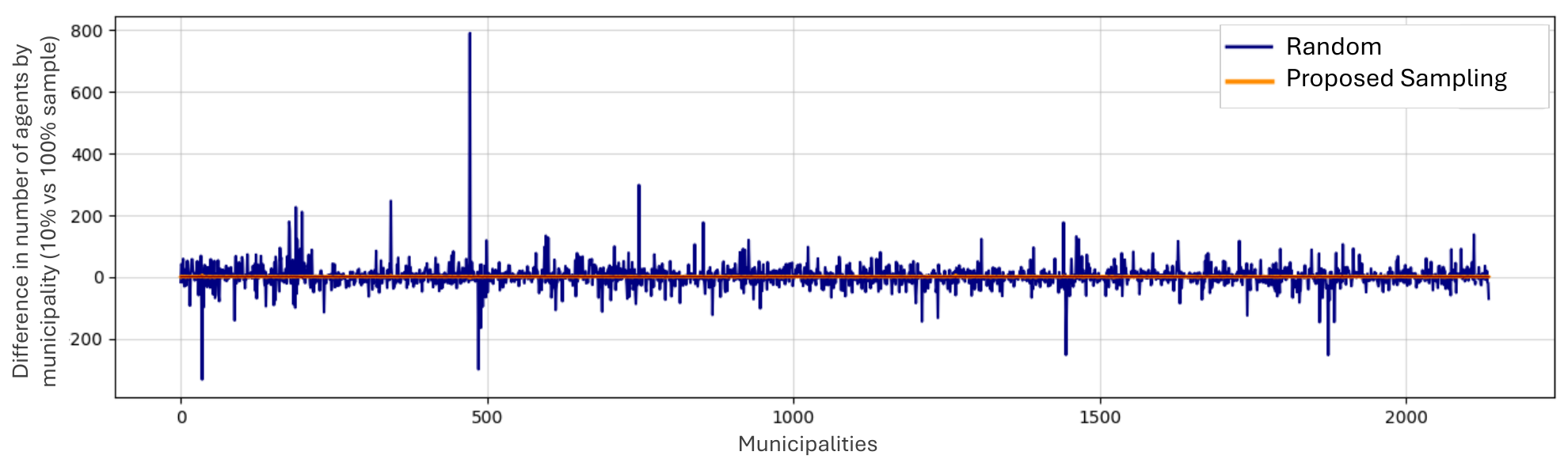}
    \caption{Difference in number of agents per municipality between the full (100\%) population and a 10\% sample, comparing random sampling and the proposed sampling approach.}
    \label{fig:samplingNumAgents}
\end{figure}

\begin{figure}[htbp]
    \centering
    \includegraphics[width=0.5\linewidth]{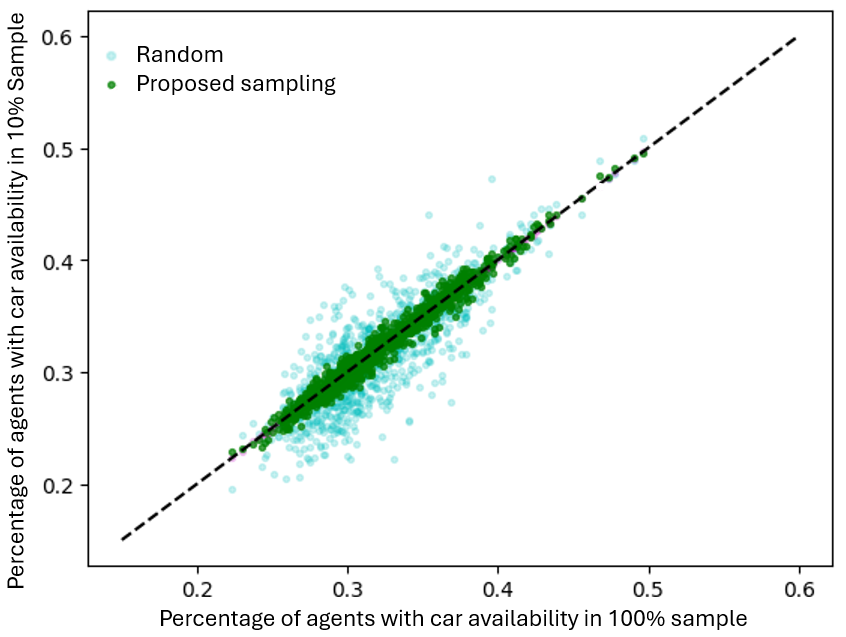}
    \caption{Difference in number of agents with car availability per municipality between the full (100\%) population and a 10\% sample, comparing random sampling and the proposed sampling approach.}
    \label{fig:samplingCarAvailability}
\end{figure}

To validate the proposed sampling approach, we assess whether it preserves the local distribution of key population attributes when compared to the full synthetic population. Specifically, we compare a 10\% sampled population against the full 100\% population using both standard random sampling and the proposed sampling procedure. The comparison focuses on car availability and the number of agents per municipality, as shown in \autoref{fig:samplingNumAgents} and \autoref{fig:samplingCarAvailability}. The results indicate that the proposed approach preserves the spatial structure of the population significantly better than random sampling, which introduces substantial local distortions. In particular, both the total number of agents per municipality and the distribution of key socio demographic attributes, such as car availability, remain much closer to the full population under the proposed method. This demonstrates that the sampling strategy maintains local representativeness.

\subsection{Light Commercial Traffic}

Light commercial vehicle (LCV) trips are generated from an aggregate OD matrix and disaggregated into individual synthetic trips with explicit spatial coordinates. OD demand is read from the LCV matrix available in the National Transport Model (NPVM), which was built based on the models developed by \cite{are2024_lcv_model}, and converted into a long-format table of origin zones, destination zones, and trip volumes. After scaling by the global downsampling factor, fractional OD flows are transformed into integer trip counts using stochastic rounding. This procedure preserves aggregate OD demand in expectation while producing a discrete set of synthetic trips. 

To assign trip origins and destinations within zones, the model combines NPVM traffic zones with enterprise locations from \texttt{STATENT}. Enterprise coordinates are spatially joined to zones and used as candidate points for sampling. For each synthetic trip, an origin point is drawn from the enterprises located in the origin zone and a destination point from those in the destination zone; if no enterprise is available in a zone, the zone centroid is used as a fallback. Departure times are then assigned using the weighted empirical distribution of trip departures observed in the Swiss microcensus for private commercial vehicle trips, aggregated into 30-minute intervals and sampled stochastically within each selected interval. The final output is a synthetic LCV trip table of 1.09 million trips containing a unique trip identifier, origin and destination zones, origin and destination coordinates, and departure time. 

\subsection{Cross-border traffic}
\label{sec:cross-border}

Input: \begin{itemize}
    \item A+GQPV 2015 and 2021 releases
\end{itemize}

\textbf{Motivation:} Agent-based transport simulations require a representation of all significant travel demand within the modelled area. Previous versions of the eqasim-switzerland pipeline focused exclusively on trips made by the resident Swiss population, leaving cross-border traffic entirely unmodelled. This is a consequential omission: at the end of 2025, more than 400 000 cross-border commuters were working in Switzerland\footnote{\href{https://www.bfs.admin.ch/bfs/en/home/statistics/work-income/employment-working-hours/economically-active-population/cross-border-commuters.html}{"Cross-border commuters", BFS website, page accessed 27/04/2026}}, the large majority coming from neighbouring countries and concentrating in border cantons. Beyond commuting, cross-border trips for leisure, shopping and other purposes add further demand that shapes infrastructure loading, particularly in agglomerations such as Geneva, Basel and Lugano, leading to more than 1 million border crossings daily\footnote{\href{https://www.bfs.admin.ch/bfs/en/home/statistics/work-income/employment-working-hours/economically-active-population/cross-border-commuters.html}{"Cross-border passenger transport", BFS website, page accessed 27/04/2026}}. Ignoring this demand leads to systematic underestimation of traffic volumes in border regions and biases the evaluation of transport policies targeting those areas.

\textbf{The A+GQPV survey:} Cross-border travel demand is derived from the Transalpine and Cross-border Passenger Transport survey (A+GQPV), conducted by the Swiss Federal Statistical Office (BFS) approximately every five years. The survey covers passenger movements across the entire Swiss border with all neighbouring countries and collects information on the transport mode used, the main trip purpose, the day type (working day or weekend), the border crossing point, and the origin and destination municipality of each trip. All observations are provided with survey weights. 

We use the 2015 and 2021 survey releases in combination. In both releases, origin and destination locations are reported at the municipality centroid level rather than as exact coordinates. However, the 2015 release exhibits an anomaly in the spatial distribution of reported locations: rather than clustering around major urban centers as expected, origins and destinations are disproportionately concentrated in smaller municipalities surrounding the main attraction zones, suggesting a geo-coding or aggregation artifact in that release. The 2021 release does not exhibit this issue and is therefore used as the source of OD pairs. To limit the influence of COVID-19 on travel demand estimates, the observation weights are rescaled to match the 2015 total counts, stratified by neighbouring country, transport mode, trip purpose, and day type. This approach combines the spatial accuracy of the 2021 OD data with the pre-pandemic demand levels recorded in 2015, providing a more representative baseline for normal cross-border travel demand.

\textbf{Attaching complete schedules:} The cross-border population is sampled consistently with the global simulation sample size, ensuring that the ratio of cross-border to resident agents remains constant across sample sizes.

Since the A+GQPV provides only a single trip per record, without departure times or a full activity chain, additional processing is required to produce agents compatible with the synthetic population generated by eqasim for Switzerland.

The first step consists of attaching a complete activity chain and 
departure times to sampled each A+GQPV record via statistical matching with the Swiss Microcensus. Microcensus records are filtered to retain only respondents making a single intermediate stop between two home activities using either car or public transport as their main mode. For each A+GQPV record, a Microcensus donor is sampled at random among those sharing the same mode and trip purpose combination. The departure times and activity durations from the donor record are then transferred to the A+GQPV agent, yielding a complete daily schedule consistent with observed Swiss travel behaviour for that mode and purpose.

The second step assigns precise activity locations. The home location of cross-border agents is retained at the municipality centroid reported in the A+GQPV, as no finer spatial resolution is available for origins outside Switzerland. The destination location within Switzerland, typically a workplace, shop, or leisure facility, is assigned using the same procedure applied to the resident Swiss population. Cross-border agents are processed first: once their destination locations have been assigned, the STATENT employment register is updated to reflect the jobs taken by cross-border workers before the location assignment procedure is run for the Swiss resident population. This ensures that workplace capacity constraints are respected consistently across both populations and avoids double-counting of job slots.

Output: \begin{itemize}
    \item Population description, trip information and vehicle list for the border-crossing population, ready to be merged with the Swiss resident population for MATSim simulations
\end{itemize}

\section{Supply Modeling}
\label{sec:supply}

This section describes the transport supply and the key behavioral components governing agents' interactions with it, including the mode choice model, the public transport fare model, and routing preferences.

\subsection{Road Network and Public Transport Schedules}

The road network is obtained from OpenStreetMap, providing a detailed representation of the street infrastructure. Public transport services are derived from GTFS data, which include schedules, routes, and stop locations. Both datasets are converted into a MATSim compatible format using the \texttt{pt2matsim} tool \citep{pt2matsim}.

\subsection{Mode Choice Model Estimation}
\label{sec:mode_choice}
We employ the discrete mode choice extension in MATSim \citep{dmc1, dmc2} to represent agents' travel decisions. Travel behavior in the simulation is governed by a discrete choice model, in which agents select among available transport modes based on their associated utilities. The model parameters are estimated from observed travel data to ensure that simulated choices are consistent with empirical behavior. The discrete mode choice framework in MATSim requires these parameters as input, which we estimate using trip records from Microcensus 2015. The model is specified as a Multinomial Logit (MNL) over five mutually exclusive alternatives: \textit{Car} (driver), \textit{Public Transport} (PT), \textit{Bicycle}, \textit{Walk}, and \textit{Car Passenger}.

Accurate utility estimation requires high-quality level-of-service attributes for each alternative. These are obtained from a routed dataset from \cite{googleData2018DmcModel} produced from the same microcensus trips using the Google Maps API, which provides mode-specific travel times and distances, and, for PT, a decomposition into access and egress time, in-vehicle time, transfer time, and number of transfers. Although the microcensus was conducted in 2015, the routed attributes were generated in 2018, when network conditions and infrastructure more closely matched those of the survey period than present-day conditions would; we therefore consider this dataset the most appropriate source of travel impedance for the estimation.

The utility functions are specified to capture the principal determinants of mode choice. For each alternative, the systematic utility combines a generalised travel impedance term, monetary cost, trip purpose effects, socio-demographic characteristics of the traveller, regional indicators, and land-use attributes at the destination. The destination land-use component is specified as a linear combination of residential population density and firm density. Firm density is included as a proxy for parking availability, as detailed spatial data on parking supply is not readily available. Car generalised time additionally incorporates parking search time, and car monetary cost encompasses both vehicle operating costs and parking fees. PT fares are computed using the cost model described in \autoref{sec:pt}, which accounts for subscription status; because subscription zones for regional subscriptions are unknown, a trainable short-distance correction term is added to the PT utility to absorb systematic pricing deviations at short ranges. The complete mathematical specification of all utility functions is provided in Appendix~\ref{appen:utilities_formulation}.
%\subsection{Improvements in modelling public transport}
\subsection{Public transport fare model}
\label{sec:pt}

\textbf{Motivation:} The previous fare model implemented in MATSim estimated public transport costs solely as a function of trip distance, an approximation that fails to capture the complexity of the Swiss tariff landscape. Switzerland's public transport system is largely governed by a patchwork of regional and national authorities, the majority of them being coordinated through the Alliance SwissPass platform. To better reflect actual passenger costs, a new fare model, based on three components, was developed in the eqasim pipeline and in its java extension.

\subsubsection{SBB}

Input: \begin{itemize}
    \item \href{https://www.allianceswisspass.ch/de/tarife-vorschriften/uebersicht}{T601 document (Alliance SwissPass)}: SBB pricing method description
    \item \href{https://www.allianceswisspass.ch/de/tarife-vorschriften/uebersicht}{T603 document (Alliance SwissPass)}: main tariff distances used by SBB
\end{itemize}

SBB fares are computed from a set of standardized tariff distances defined between station pairs, rather than from geographic or network distance. These tariff distances generally reflect the physical rail network, but may include surcharges for high-demand or high-performance lines, causing them to deviate from the shortest-path network distance. Once the tariff distance for a given origin-destination pair is determined, a set of pricing coefficients is applied to yield the final fare. The per-kilometer cost decreases as total distance increases, so that, for instance, a 10\,km trip incurs a substantially higher per-kilometer fare than a 250\,km trip.

To reconstruct this pricing structure, we use the T603 document, 
published by Alliance SwissPass, which enumerates the tariff distance 
between pairs of SBB stations. The PDF is parsed and assembled into 
a weighted graph, from which tariff distances are computed for all 
relevant origin-destination stop pairs. In addition, the distance 
rounding procedure and per-kilometer pricing coefficients are extracted 
from the T601 document, also published by Alliance SwissPass.

Output: \begin{itemize}
    \item a csv table mapping pairs of GTFS stop identifiers to their corresponding SBB tariff distance
\end{itemize}

\begin{figure}
    \centering
    \includegraphics[width=0.7\linewidth]{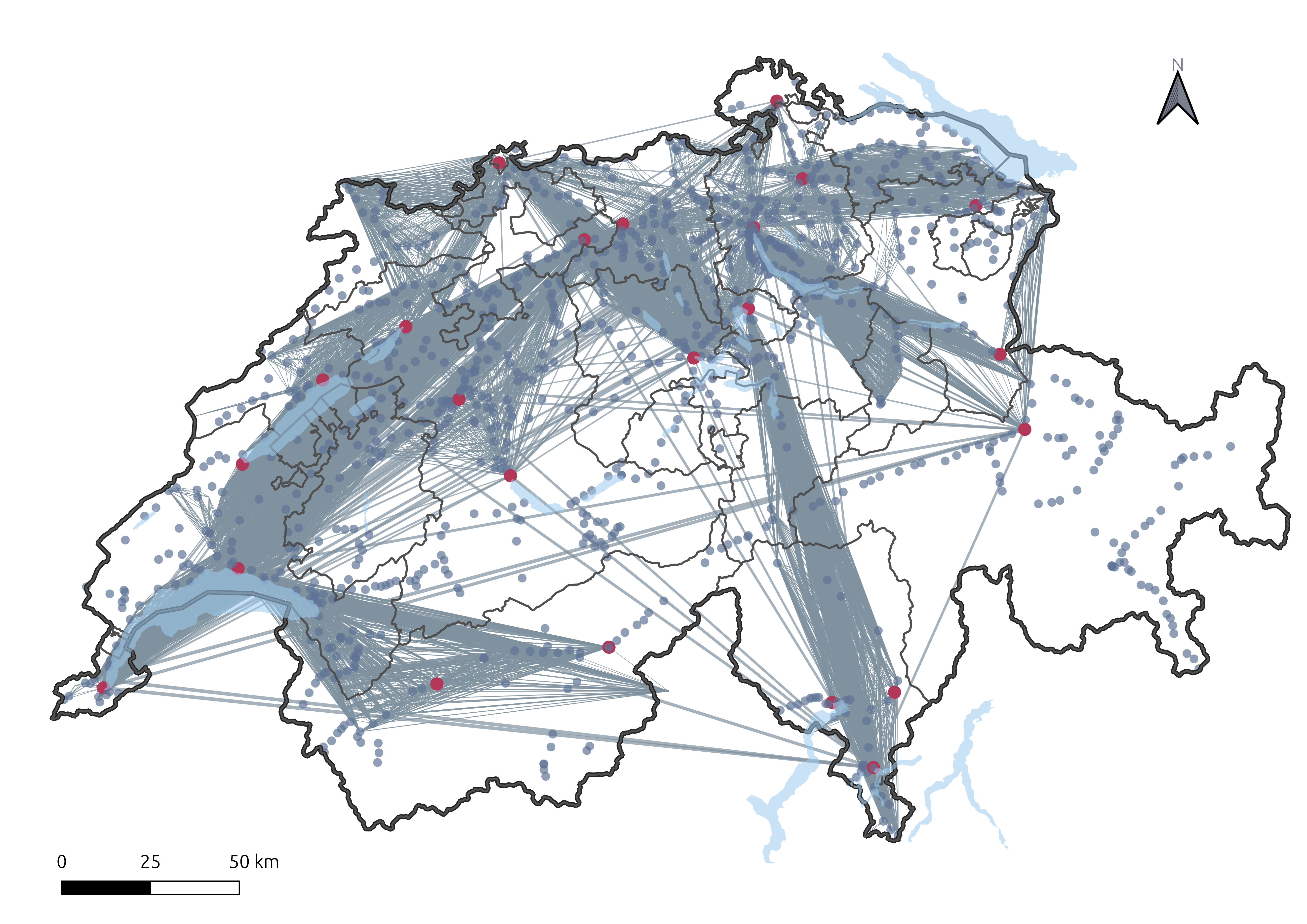}
    \caption{Origin-destination pairs for which the tariff distances were computed}
    \label{fig:sbb_od}
\end{figure}

Results: \autoref{fig:sbb_od} shows all origin-destination pairs of stations served by SBB, for which the tariff distances were computed.

\subsubsection{Local operators}

Input: \begin{itemize}
    \item \href{https://www.allianceswisspass.ch/de/tarife-vorschriften/uebersicht/Tarife-der-Verbuende}{T651 documents (Alliance SwissPass)}: one per local operator, describing the fare zone structure
\end{itemize}

In Switzerland, regional public transport is organized through  \textit{Tarifverbünde}: fare associations that group multiple operators under a common zone-based pricing system. In such systems, the fare depends on the number of zones traversed rather than the distance traveled, and each PT stop is assigned to one or more zones within its operator's network. This model covers 18 \textit{Tarifverbünde}, including Arcobaleno (Ticino), A-Welle (Aargau), Frimobil (Freiburg), Libero (Bern), Mobilis (Vaud), OndeVerte (Neuchatel), Ostwind (St-Gallen, Schaffhausen, and Thurgau), TNW (Basel), TVSZ (Schwyz), Unireso (Geneve), ZVB (Zug), and ZVV (Zurich).

For each modelled \textit{Tarifverbund}, Alliance SwissPass publishes a dedicated T651 document describing its fare zone structure. These documents are not standardized in format: some provide a tabular list of stops with their associated zone or zones, while others contain only a schematic zone plan. For the former, stop names and zone memberships are extracted automatically. For the latter, the complexity of interpreting schematic zone plans reliably impeded full automation, and zone assignments were therefore performed manually. The resulting operator-level tables are then consolidated into a single dataset, reconciling cases where a stop is served by more than one \textit{Tarifverbund} and therefore carries multiple (operator, zone) pairs.

Pricing information, including zone fares and applicable discounts, varies considerably across operators and is not systematically machine-readable from the T651 documents. This information was therefore collected manually into a structured XML file, covering all 18 \textit{Tarifverbünde} as well as SBB. A flexible schema was developed to accommodate the diversity of tariff structures encountered, supporting both zone-based and distance-based systems as well as operator-specific discounts.

Output: \begin{itemize}
    \item A CSV table mapping each GTFS stop identifier to the set of 
    operators and fare zones relevant for pricing.
    \item A manually curated XML file collecting the pricing rules of 
    all modelled operators, including SBB and all 18 
    \textit{Tarifverbünde}.
\end{itemize}

\begin{figure}
    \centering
    \includegraphics[width=0.7\linewidth]{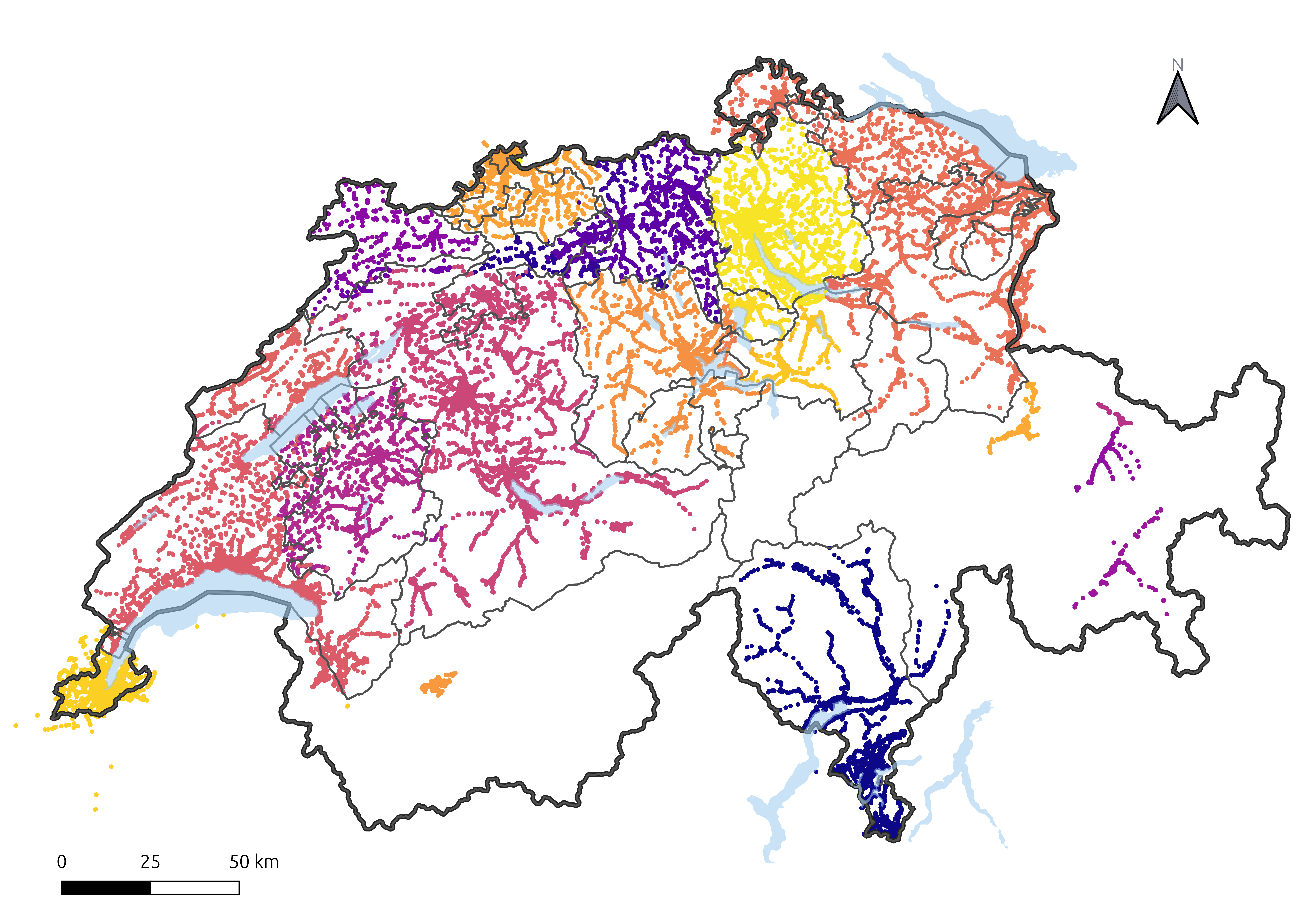}
    \caption{The 18 Tarifverbünde}
    \label{fig:pt_tarifverbuende}
\end{figure}

Results: \autoref{fig:pt_tarifverbuende} shows the reconstructed coverage areas of the 18 Tarifverbünde, each Tarifverbund being represented by one color. 

\subsubsection{Backup model}

For trips or trip segments operated neither by SBB or any of the 18 modelled \textit{Tarifverbünde}, such as PostAuto services, small mountain railway companies or funiculars, a distance-based backup model was estimated.

To construct a training dataset, origin-destination pairs were generated from all GTFS stops in Switzerland and sampled, and the SBB website was queried programmatically to retrieve fare information for each pair.  After removing requests that returned no result, approximately 28700 valid price estimates were obtained. All estimates correspond to second class fares with a half-fare subscription (\textit{Halbtax}), as this fare category was the most readily accessible through the journey planner interface.

\begin{figure}
    \centering
    \includegraphics[width=0.5\linewidth]{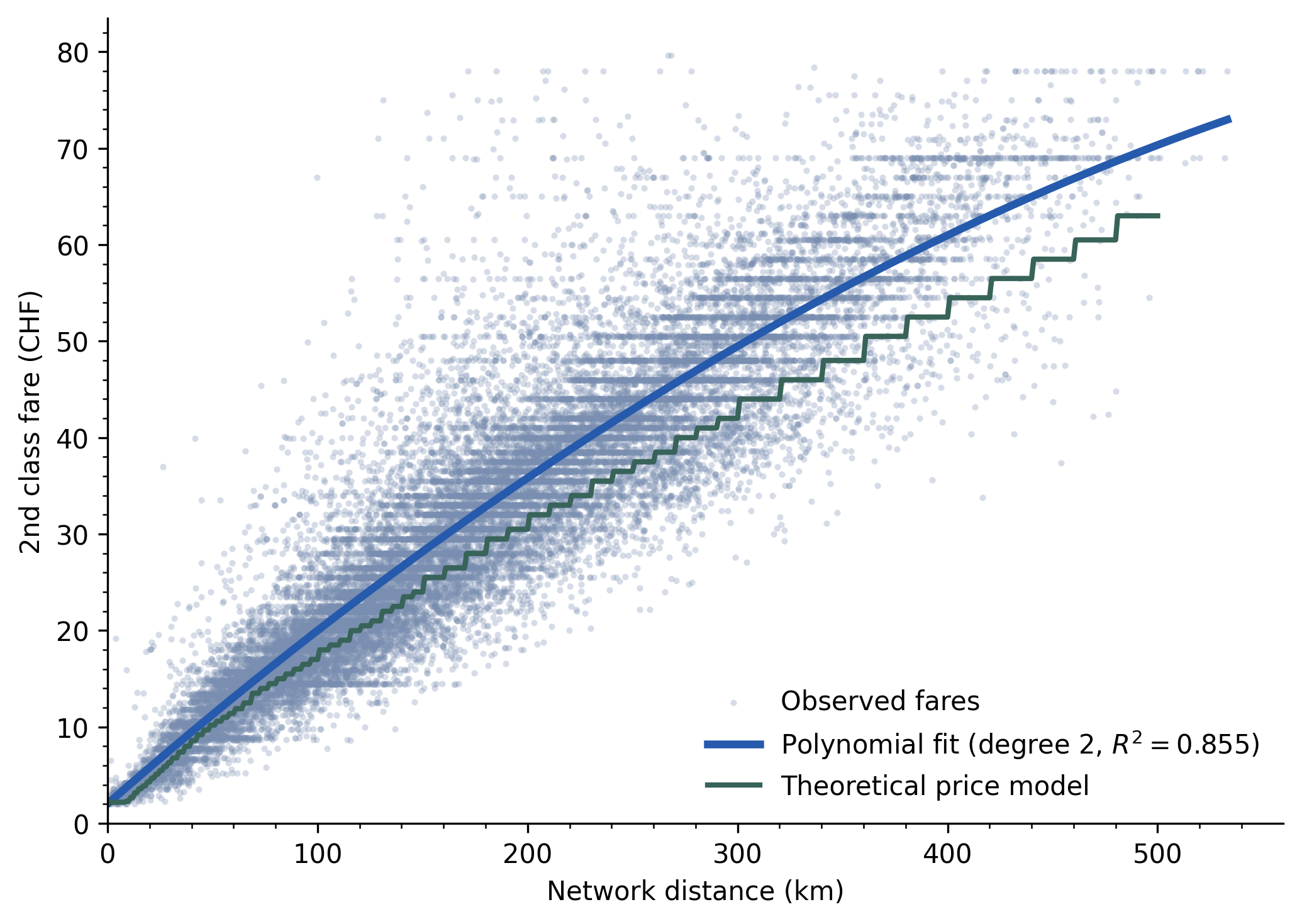}
    \caption{Fare estimates retrieved from the SBB website as a function of traveled distance, with the fitted polynomial model}
    \label{fig:pricemodel}
\end{figure}

A polynomial regression model was then estimated, relating the fare to  the traveled distance. For reference, the theoretical SBB price curve, computed by applying the official SBB pricing coefficients to the network distance directly, without any tariff distance surcharges, is shown alongside the fitted model in \autoref{fig:pricemodel}. The theoretical curve systematically underestimates observed fares, which is largely explained by the tariff distance surcharges applied by SBB on high-demand lines: these surcharges inflate the effective tariff distance beyond the network distance, pushing observed fares above the theoretical baseline. The polynomial fit, shown in \autoref{fig:pricemodel}, achieves a coefficient of determination of $R^2 = 0.855$, indicating that distance alone explains the large majority of fare variation across the sampled pairs, with residual variance likely attributable to operator-specific surcharges or policies.

Output: \begin{itemize}
    \item A polynomial fare function mapping traveled distance to an estimated second-class half-fare price, applied to all trips or segments outside the coverage of the SBB and \textit{Tarifverbund} models.
\end{itemize}

\subsubsection{Fare computation}

While the data processing stages described above are implemented in \texttt{eqasim-switzerland}, the actual fare computation takes place in \texttt{eqasim-java}. The three outputs produced in the stages described in the previous paragraphs, namely the SBB tariff distance table, the stop-level zone and \textit{Tarifverbund} attribution, and the XML pricing file, are passed to \texttt{eqasim-java} through the MATSim configuration and loaded at initialization.

During the replanning stage, fares are computed at the trip level. For each public transport trip undertaken by an agent, the sequence of public transport lines used is traversed and the pricing authority or authorities responsible for each segment are identified. For trips crossing the boundary between two pricing systems, or involving operators with overlapping coverage, a priority-based heuristic determines which authority is responsible for pricing. Each operator is assigned a priority index, and the algorithm identifies the highest-priority operator that provides continuous coverage across all segments of the trip. If no single operator covers the entire trip, responsibility is split at the point where coverage changes: each portion is priced by the highest-priority operator able to serve it. Once all segments have been processed, the per-segment information is aggregated into a consistent set of attributes, covering the relevant authorities, zone sequences and tariff distances, which is passed to a fare calculator. The fare calculator applies the pricing rules defined in the XML file and returns the total trip cost, drawing on the SBB model, the appropriate \textit{Tarifverbund} zone model, or the backup model depending on the operators involved.

\subsection{Public transport routing preferences}

Input: \begin{itemize}
    \item Microcensus 2015 trip data
\end{itemize}

\textbf{Motivation:} SwissRailRaptor, the PT routing algorithm used in the MATSim simulation, relies on a set of parameters governing route choice behaviour, including mode-specific values of time and transfer penalties. These parameters determine, for instance, the degree to which agents prefer rail over bus, or how they weigh transfers between different modes. Rather than adopting generic values, we calibrate these parameters to reproduce observed PT travel behaviour at the population level.

\textbf{Reference dataset:} Observed PT travel behaviour is derived from the Swiss Microcensus on Mobility and Transport. PT trips are identified and characterized along several dimensions: the number of legs by mode category and the number of transfers by transfer type. 

Three mode categories are distinguished for legs: (a) train, (b) metro and tram, and (c) bus and other. For transfers, three categories are defined based on the modes involved: train-to-train, train-to-other or other-to-train, and other-to-other. These aggregate characteristics form the reference distribution against which simulated trips are compared.

\textbf{Optimization:} Initial parameter values are drawn from the mode choice model estimated by \cite{ARE-SP}, a stated preference study conducted on behalf of ARE, providing behaviorally grounded starting values for the value of time by mode and transfer penalties. They are shown in \autoref{tab:pt_param}. In the estimation of this mode choice model, intermodality was considered neither in the transfer penalty evaluation, which is why the initial values of all three transfer penalties are initialized to the same value, nor were mode preferences assessed, which explains why the three in-vehicle values of time are initialized to the same reference value of -1.00 $h^{-1}$.

The calibration is formulated as an optimization problem minimizing the deviation between simulated and observed trip characteristics. At each iteration, Microcensus trips are routed through the simulation network using the current parameter set, and the resulting distribution of legs by mode and transfers by category is computed. An error function measures the discrepancy between this distribution and the reference. Parameter updates are proposed by the Covariance Matrix Adaptation Evolution Strategy (CMA-ES), a derivative-free optimization algorithm well suited to non-convex problems. At each iteration, CMA-ES evaluates multiple candidate parameter sets and uses the resulting error values to determine the most promising direction for further exploration. The procedure continues until no further improvement is achieved. The calibrated parameters are: mode-specific values of time for train, metro/tram, and bus, and transfer penalties for the three transfer categories defined above.

The calibration procedure is fully integrated within the eqasim-switzerland pipeline, allowing users to re-run the calibration on updated data or for different study areas. However, given the computational cost of the procedure, which requires more than twelve hours to converge, the calibration is skipped by default. Instead, the calibrated parameter values reported in \autoref{tab:pt_param} are passed directly to the MATSim simulation, ensuring that out-of-the-box runs benefit from the calibrated routing behaviour without incurring the associated runtime overhead.

Output: \begin{itemize}
    \item The set of calibrated PT routing parameters, that is used by SwissRailRaptor in MATSim simulations 
\end{itemize}

\begin{figure}
    \centering
    \includegraphics[width=0.9\linewidth]{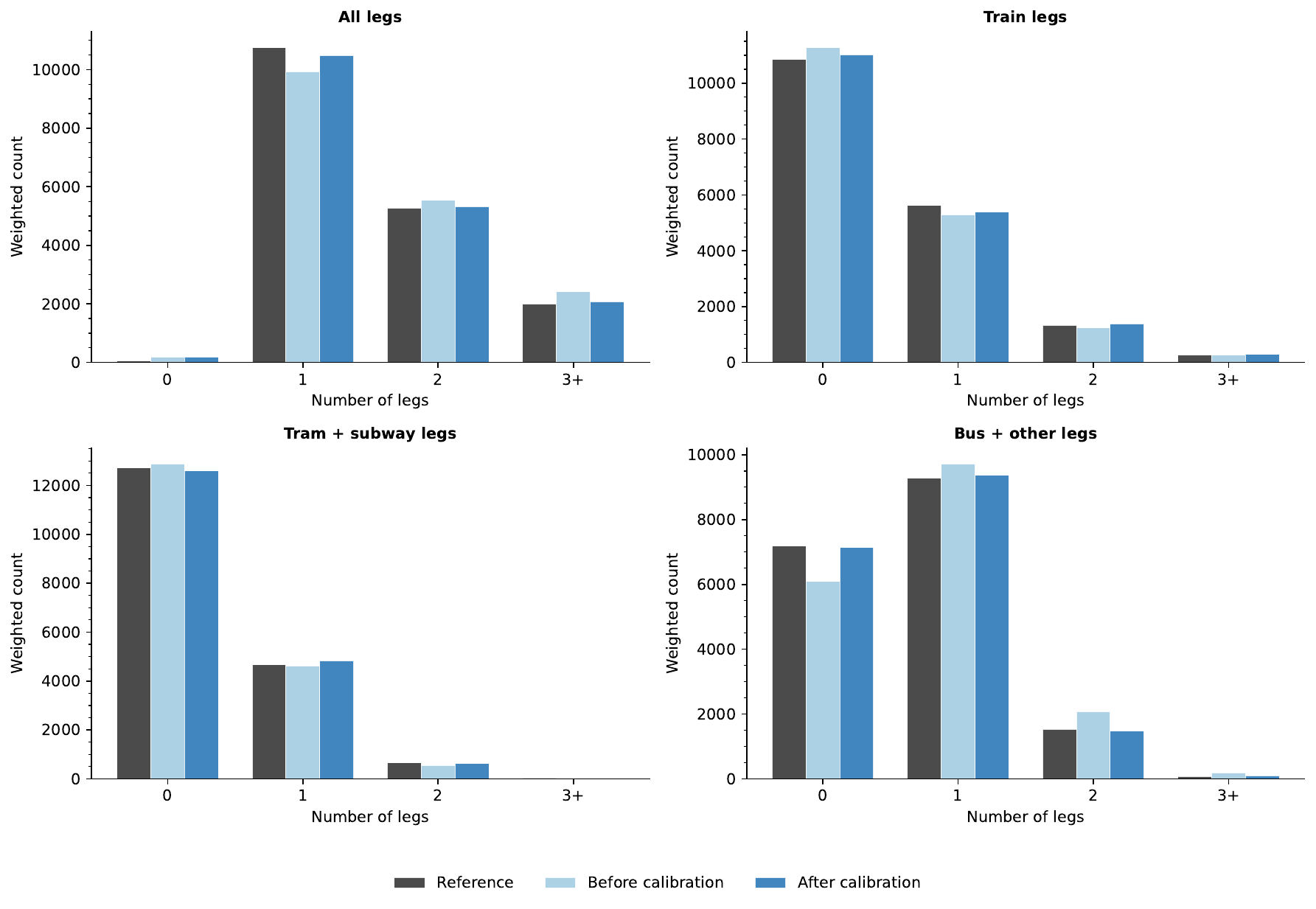}
    \caption{Distribution of number of legs by mode, in the reference dataset and before and after calibration}
    \label{fig:legs_pt_calibration}
\end{figure}

\begin{figure}
    \centering
    \includegraphics[width=0.9\linewidth]{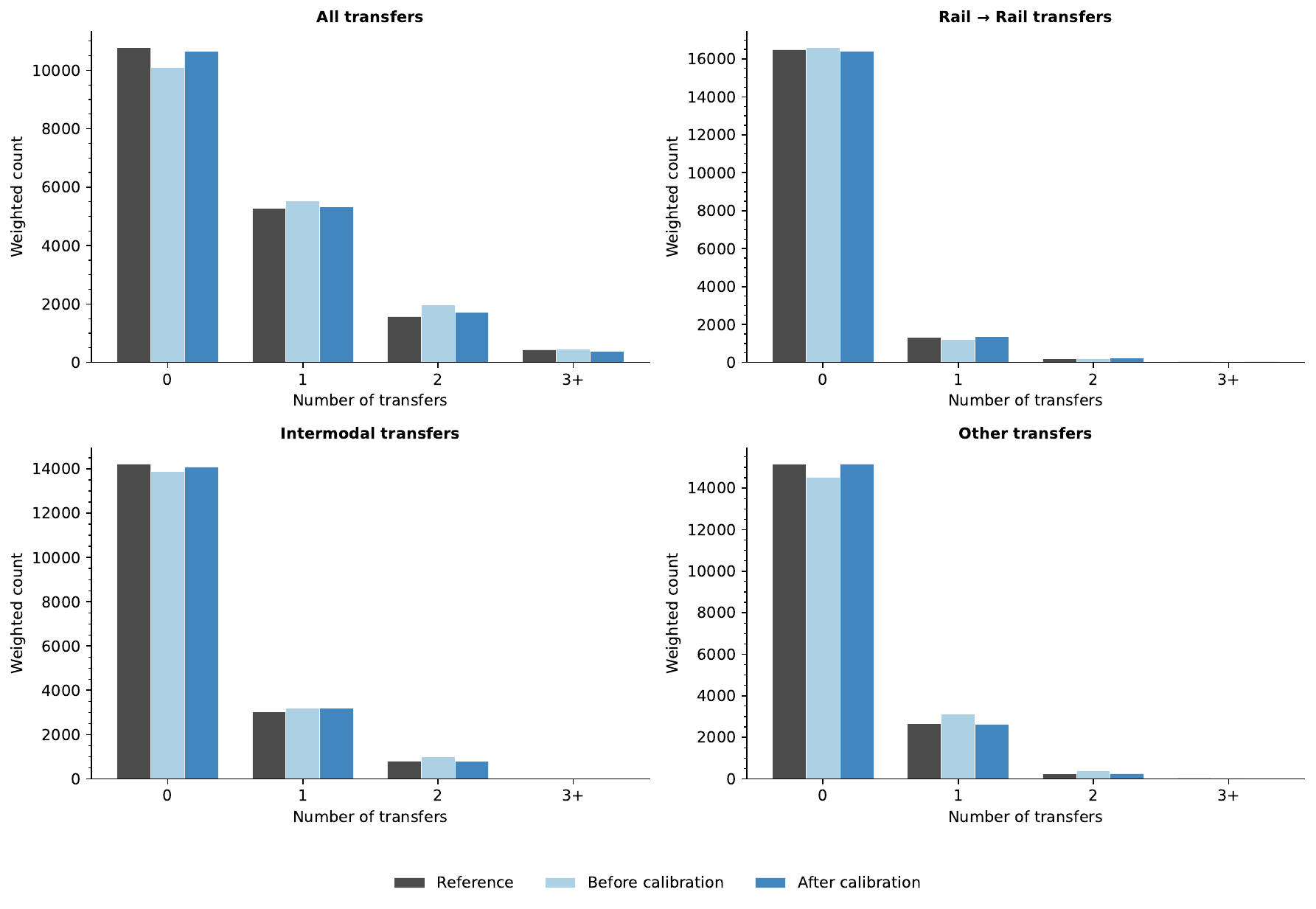}
    \caption{Distribution of number of transfer by transfer category, in the reference dataset and before and after calibration}
    \label{fig:transfers_pt_calibration}
\end{figure}

\textbf{Results:} The calibrated parameter values are reported in \autoref{tab:pt_param}. The in-vehicle value of time for bus and other modes increases substantially in magnitude relative to the train reference, indicating that agents find bus travel significantly less comfortable or desirable than rail. Tram and metro, by contrast, are estimated to be marginally more attractive than train, reflecting their generally higher quality of service compared to bus. Additionally, the transfer penalties reveal a clear hierarchy: transfers between train services remain the least penalized, while intermodal transfers (between train and bus or tram, or vice-versa) carry the highest penalty, nearly twice that of train-to-train transfers. Transfers between non-rail modes occupy an intermediate position. This pattern is consistent with the notion that intermodal transfers impose greater cognitive and physical effort on passengers, as they typically involve platform changes across different infrastructure types. \autoref{fig:legs_pt_calibration} and~\autoref{fig:transfers_pt_calibration} compare the distributions of legs by mode and transfers by type before and after calibration against the Microcensus reference. The calibrated parameters bring the simulated distributions substantially closer to the reference across all categories, although some residual discrepancies remain.

\begin{table}
    \centering
    \begin{tabular}{|l|r|r|}
        \cline{2-3}
        \multicolumn{1}{c|}{} & Before calibration & After calibration  \\
        \hline
        \multicolumn{3}{|c|}{\textbf{In-vehicle values of time [$h^{-1}$]}} \\
        \hline
        train (reference) & -1.00 & -1.00 \\
        tram + subway & -1.00 & -0.95 \\
        bus + other & -1.00 & -1.29 \\
        \hline
        \multicolumn{3}{|c|}{\textbf{Other values of time [$h^{-1}$]}} \\
        \hline
        walk (non calibrated) & \multicolumn{2}{c|}{-1.35} \\
        wait (non calibrated) & \multicolumn{2}{c|}{-1.29} \\
        \hline
        \multicolumn{3}{|c|}{\textbf{Transfer penalties [-]}} \\
        \hline
        train $\leftrightarrow$ train & 0.09 & 0.07 \\
        train $\leftrightarrow$ other & 0.09 & 0.16 \\
        other $\leftrightarrow$ other & 0.09 & 0.12 \\
        \hline
    \end{tabular}
    \caption{Public transport routing parameters, before and after optimization}
    \label{tab:pt_param}
\end{table}

\section{Automatic Calibration}
\label{sec:calibration}
Agent-based transport models such as MATSim occupy a unique position in the modeling landscape: unlike classical four-step models, where OD matrices are iteratively adjusted until simulated link volumes match observed counts, they generate demand bottom-up from individual activity chains and utility-driven mode and route choice. This structural difference has profound implications for calibration. Directly fitting synthetic demand to traffic counts would risk overfitting to a single observed system state, severely limiting the model's predictive power for scenario analyses such as policy interventions, land-use shifts, or pricing reforms. Our calibration objective is therefore more principled: to ensure that travel times and mode shares in the simulated network are consistent with real-world conditions, which is the true prerequisite for meaningful behavioral outputs. Consequently, travel time accuracy takes precedence over volume matching, as travel times directly inform the generalized cost terms that govern agent decision-making, whereas traffic counts are merely emergent equilibrium outcomes with no direct behavioral weight.

\subsection{Motivation and Calibration Strategy}

Achieving consistency between simulated and observed behavior requires correcting for 
two classes of systematic bias.

The first is on the demand side: simulation and behavioral models inevitably simplify real-world decision processes  \citep{CalUncertainty}. Survey data may be incomplete or unrepresentative, and latent 
determinants of travel behavior, comfort, perceived safety, crowding in public 
transport, are not explicitly represented in MATSim \citep{rakow2025advancing} and are 
instead absorbed into alternative-specific constants (ASCs). Because these unobserved 
factors vary spatially, reproducing accurate local mode shares requires region-specific 
adjustment; we therefore calibrate ASCs at the cantonal level.

The second class of bias is on the supply side. MATSim road networks are 
typically derived from OpenStreetMap (OSM) data, which introduces 
several systematic approximations: speed limits serve as proxies for free-flow speeds, 
link capacities are unobserved, and physical attributes such as road grade, surface 
quality, and pedestrian interference are generally unavailable. These data limitations 
are compounded by MATSim's mesoscopic formulation, which does not explicitly simulate 
traffic signals, lane-changing behavior, or detailed vehicle interactions. Intersection 
delays, acceleration losses, and local friction effects are consequently absent from the 
model unless explicitly introduced. The net result is that simulated travel times are 
systematically shorter than observed values, particularly in urban areas 
\citep{ziemke2019matsim, Rakow2024, Lu2025, Kickhofer2016}, a bias that distorts route 
choice, since the routing cost function is primarily driven by travel time, but also the mode choice.

We address these two classes of bias through four calibration components, applied in 
sequence: (\textit{i})~intersection delays, which introduce explicit penalties for 
signalized and unsignalized intersections; (\textit{ii})~free-speed adjustment, in 
which link-level free-flow speeds are recalibrated using travel time data from the 
TomTom API; (\textit{iii})~routing calibration, where car route-choice disutility 
parameters are adjusted against traffic count data; and (\textit{iv})~mode choice 
calibration, in which ASCs are fitted at the cantonal level to reproduce observed mode 
shares. Each component is described in a dedicated subsection below.

\subsection{Methodology}

Calibration is widely recognized as one of the most challenging tasks in agent-based 
modeling \cite{mehrabani2023development,caldib}. Standard approaches involve running multiple independent 
simulations across parameter configurations and selecting those that minimize discrepancy 
with empirical observations \citep{horl2022exploring, pso1, advancingCalibration}, a process that typically relies on 
black-box optimization algorithms requiring repeated full simulation runs. We depart from this paradigm by adopting the methodology introduced 
in our previous work \citep{caldib}, in which parameters are updated \emph{within} 
MATSim simulation loop itself and converge jointly with demand, route choice, and congestion 
patterns. Conceptually, this in-loop approach resembles stochastic batch optimization: 
each iteration produces a noisy estimate of system performance, and parameter updates 
are smoothed across iterations to ensure stable convergence. This eliminates the need 
for costly outer optimization loops and yields calibrated parameters that are 
dynamically consistent with the simulated equilibrium.

\subsection{Mode choice calibration with canton-specific ASCs}
\label{sec:modeChoiceCalibration}
For each canton, we calibrate ASCs for \texttt{car}, \texttt{pt}, \texttt{walk}, \texttt{bike}, and \texttt{car\_passenger}, using \texttt{pt} as reference mode. Let \(\mathcal{R}_k^c\) denote agents living in canton \(c\) who replanned since the previous calibration update. The simulated share of mode \(m\) in canton \(c\) at iteration \(k\) is computed only on this subset:
\begin{equation}    
\hat{s}_{m,c}^{(k)}
=
\frac{\sum_{n \in \mathcal{R}_k^c} \mathbf{1}(m_n=m)}
{\sum_{n \in \mathcal{R}_k^c} 1}.
\end{equation}

Given target share \(s_{m,c}^*\) (estimated from Microcensus 2015), ASC updates use a log-ratio correction relative to reference mode \(o=\texttt{pt}\):
\begin{equation} \label{equa:updateAlpha}
\tilde{\alpha}_{m,c}^{(k+1)}
=
\alpha_{m,c}^{(k)}
+
\left[\log s_{m,c}^{*}-\log \hat{s}_{m,c}^{(k)}\right]
-
\left[\log s_{o,c}^{*}-\log \hat{s}_{o,c}^{(k)}\right].
\end{equation}

Then we apply exponential smoothing:
\begin{equation} 
\alpha_{m,c}^{(k+1)}
=
\beta_k \cdot \alpha_{m,c}^{(k)}
+
(1-\beta_k)\cdot \tilde{\alpha}_{m,c}^{(k+1)},
\end{equation}
with an iteration-dependent \(\beta_k\) to reduce oscillations.

To stabilize updates, calibration is performed with a batch-threshold rule. For each canton \(c\), we accumulate replanned trips across iterations since the last update. Let \(N_c^{(k)}\) be this cumulative count and \(B\) the batch limit. If \(N_c^{(k)} \ge B\), ASCs for canton \(c\) are updated at iteration \(k\), and counters are reset for that canton. If \(N_c^{(k)} < B\), no update is made and newly observed replanned trips are merged with previous ones until the threshold is reached.

\subsection{Free-speed calibration from observed travel times}
\label{sec:calTraveltimes}
Free speed parameter calibration is grounded in empirical trip travel times. To establish a robust baseline, travel times from four commercial routing providers, namely Google, TomTom, Mapbox, and HERE, were compared, revealing non negligible discrepancies among them, a finding that is consistent with previous observations reported in \cite{Rakow2024,sallard2021modeling}. Given that commercial providers inherently involve estimation uncertainties, the calibration objective is not to replicate exact point to point travel times, but rather to reproduce the empirical spatial and temporal patterns of network performance. TomTom was selected as the reference data source for all subsequent calibration and validation exercises.

The calibration trip dataset combines observed trips extracted from Microcensus 2015 with a supplementary set of randomly generated OD pairs, uniformly distributed across the network. To ensure meaningful comparisons, the dataset undergoes spatial filtering. Trips with access or egress distances exceeding 200 m are excluded to mitigate biases arising from departure and arrival link mismatches between the TomTom and MATSim networks. Additionally, trips shorter than 2 km are omitted. Short distance trips are particularly susceptible to large relative errors when minor map matching discrepancies occur. For instance, when an origin or destination lies mid link, differing node selection conventions between the external API and the MATSim routing engine can introduce artificial travel time deviations that obscure genuine calibration signals. Excluding these cases ensures that parameter adjustments target structurally meaningful network performance rather than artifacts of spatial discretization.

With the reference dataset and trip sample established, free speed calibration is implemented iteratively within the MATSim framework. Following an initial warm up period of $N^w_{fc}$ iterations, calibration updates are triggered every $N_{fc}$ iterations. At each update step, the filtered OD trips are routed on the current simulated network under prevailing congestion conditions. Links are grouped by road category and municipality type, and each group ($g$) is associated with a multiplicative free speed factor ($f_g$). This factor is updated proportionally to the discrepancy between simulated and reference travel times, progressively aligning the network baseline speed profile with empirical observations.

For each accepted routed trip ($r$), a weight is assigned to every traversed link ($a$) as:
\begin{equation}
w_{r,a} = \frac{t^{\mathrm{sim}}_{r,a}}{T_r^{\mathrm{sim}}},
\end{equation}
which represents the share of the simulated travel time spent on that link. The observed travel time is distributed across links using the same weights:
\begin{equation}
t^{\mathrm{obs}}_{r,a} = w_{r,a} \cdot T_r^{\mathrm{obs}}.
\end{equation}

Based on the difference between simulated and observed speeds, a link-level correction is computed and normalized by the current link free speed, yielding a candidate multiplicative factor ($\phi_{r,a}$). Group-level candidate factors are then obtained through a robust weighted aggregation (trimmed weighted mean) of ($\phi_{r,a}$) within each group.

Finally, group-level factors are updated using bounded and smoothed steps:
\begin{equation}
f_g^{(k+1)} =
\mathrm{clip}\left(
f_g^{(k)} + \eta_k , \Delta_g^{(k)},
\left[f_{\min}, f_{\max}\right]
\right),
\end{equation}
where ($\Delta_g^{(k)}$) denotes a bounded adjustment toward the group-level candidate factor, and ($\eta_k$) is an adaptive step size. To ensure stable convergence, we impose a minimum sample size per group and temporarily freeze updates when no further improvement is observed.

\subsection{Routing Penalty Calibration from Traffic Counts}
\label{sec:calRouting}

In MATSim, car trips are assigned via a least-cost path algorithm, where each network link is associated with a generalized routing cost. In the baseline configuration, this cost is defined exclusively by travel time, implicitly assuming homogeneous route preferences across all infrastructure types. To account for unobserved factors influencing driver behavior, such as road quality, intersection complexity, or latent preferences for certain road classes, a link-category-specific penalty term is introduced and calibrated against empirical traffic observations.

The calibration relies on publicly available traffic count data as an empirical reference for observed network usage. The reference dataset aggregates average weekday volumes from monitoring stations across multiple Swiss cantons and the national highway network over a full calendar year, providing a stable spatial baseline for traffic demand. Count station coordinates are automatically map-matched to the simulation network; however, given potential geolocation inaccuracies and topological mismatches, a rigorous filtering protocol is applied. Stations exhibiting implausible link classifications or extreme simulated-to-observed volume deviations are excluded to ensure that the reference dataset reflects only reliably matched locations.

Calibration is achieved by introducing category-specific routing penalty parameters, denoted $p_c$, which augment the base travel time cost. These parameters capture systematic route choice biases associated with different functional link classifications (e.g., motorway, arterial, secondary). The generalized routing cost $C_a$ for link $a$ is formulated as:
\begin{equation}
C_a = t_a + p_{c(a)} \cdot t^{\mathrm{free}}_a,
\end{equation}
where ($t_a$) denotes the congested travel time on link ($a$), and ($t^{\mathrm{free}}_a$) is the corresponding free-flow travel time. Additional modifiers can be introduced for specific link types (e.g., ramps or trunk roads).

At each update step, simulated link flows are compared with observed traffic counts by category. Let ($e_c^{(k)}$) denote the discrepancy for category (c) at iteration (k), based on an unbiased error estimate when available. The penalty parameters are then updated as:
\begin{equation}
p_c^{(k+1)} =
\mathrm{clip}\left(
p_c^{(k)} + \eta_k \cdot e_c^{(k)},
\left[p_{\min}, p_{\max}\right]
\right),
\end{equation}
where ($\eta_k$) is an adaptive learning rate. Updates are smoothed across iterations to improve stability and prevent oscillations. As with the other calibration components, this procedure is embedded within the MATSim simulation loop, allowing route costs, route choices, and congestion patterns to evolve jointly with parameter updates.

\subsection{Intersection delay}

To better represent urban driving conditions, we introduce an intersection-delay module that adds dynamic crossing penalties. The module is integrated within the MATSim simulation loop: link flows are collected at each iteration, intersection delays are recomputed based on these flows, and the updated delays are used in the traffic simulation.

Two types of intersections are considered. For signalized intersections (with traffic light locations obtained from OpenStreetMap), delays are estimated using Webster's formula \citep{websterTraffic}. Incoming link flows and phase-like link groupings are used to derive time-dependent delay values for each time bin. A detailed description of the methodology can be found in \cite{sallard2021modeling}. In contrast to \cite{sallard2021modeling}, which requires two separate simulation runs, one to estimate delays and another to apply them statically without feedback, our approach updates delays dynamically at each iteration based on the current traffic flows. This is particularly important because, when delays are applied statically, resulting changes in route and mode choice can alter traffic patterns, which in turn would affect intersection delays, such feedback effects are not captured in a static implementation.

For unsignalized intersections, delays are computed using the model proposed in \cite{shahparDelayModel}, which accounts for intersection geometry (e.g., node degree and a proxy for right-of-way) as well as flow-dependent saturation effects. In both cases, delays are precomputed for each link and time bin at the beginning of each MATSim iteration.

During simulation, the effective crossing penalty is selected based on intersection type and time. If a delay estimate for a signalized intersection is available, it is applied; otherwise, the unsignalized delay is used. To prevent unrealistic over-penalization at closely spaced intersections, the model enforces a minimum distance between consecutive delay applications for the same vehicle, such that once a delay is incurred at the end of a link, no additional delay is applied until the vehicle has traveled at least this minimum distance. This approach provides a computationally efficient yet flow-responsive representation of intersection control effects.

\section{Results}
\label{sec:results}
This section evaluates the behavioral and operational performance of the simulated network. Validation is structured around three empirically grounded dimensions: mode choice distributions, car travel times, and spatial traffic volumes. Simulated outputs are benchmarked against the 2015 Swiss Microcensus (mode shares), TomTom-derived routing data (travel times), and permanent count station records from multiple cantons (traffic volumes). The simulation configuration and iterative replanning protocols that underpin these results are outlined below, followed by the comparative validation analysis.

\subsection{Simulation Settings}
The simulation is executed on a 10\% sample of the Swiss synthetic population, covering five transport modes: private car, public transport (PT), walking, cycling, and car passenger. Sampling a fraction of the full population is standard practice in MATSim to balance computational tractability with behavioral realism \citep{llorca2019effects}.

Mode choice is modeled using the discrete mode choice (DMC) extension proposed in \cite{dmc1, dmc2}, which integrates a utility-based choice model (estimated in \autoref{sec:mode_choice} and calibrated in \autoref{sec:modeChoiceCalibration}) directly into the replanning framework. During each iteration, 5\% of agents are selected for mode choice replanning, while an additional 5\% undergo route replanning. To enhance convergence stability and computational efficiency, we employ the deterministic sampling strategy proposed by \cite{balac2025mode}. This approach ensures that agents facing equivalent utility values retain their previously selected mode during replanning, rather than resampling stochastically. The method accelerates equilibrium attainment without compromising behavioral accuracy or introducing artificial mode-switching noise.

Despite stable aggregate mode shares, we observed persistent fluctuations in link-level traffic counts across iterations. These oscillations arise from inherent stochasticity in the replanning process \citep{tchervenkov2020improved} and are further amplified by artifacts of MATSim's queue-based traffic model (QSim), particularly for short links \citep{dib2025deep, triebke2023bridging}. To mitigate this noise and improve iterative stability, we implement two complementary adjustments. First, replanning strategy weights are progressively decayed over iterations: the initial 5\% rates for mode choice and rerouting are gradually reduced until they stabilize at 1\% each, thereby limiting plan modifications in later stages. Second, during the rerouting phase, we adopt an improvement-scaled acceptance mechanism proposed in \cite{tchervenkov2020improved}. When a newly computed route offers a lower generalized cost than the current itinerary, the probability of adopting the new route is scaled by the magnitude of the improvement. This ensures that agents are more likely to switch for substantial gains while avoiding unnecessary route changes for marginal improvements, further dampening iterative oscillations and promoting smoother convergence.

\subsection{Mode Shares}
\label{subsec:mode_shares}

\begin{figure}[h!]
    \centering
    \includegraphics[width=0.6\linewidth]{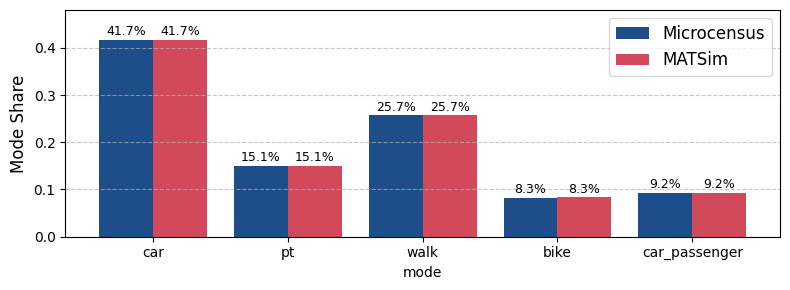}
    \caption{Global mode shares: MATSim simulation vs.\ Swiss Microcensus.}
    \label{fig:mode_shares_global}
\end{figure}

\autoref{fig:mode_shares_global} shows the global mode share comparison between the MATSim simulation and Microcensus 2015. The simulated distribution closely reproduces the observed shares across all five modes. Car remains the dominant mode, followed by walk and PT, while car passenger and bike represent smaller fractions of trips.

\begin{figure}[h!]
    \centering
    \includegraphics[width=0.7\linewidth]{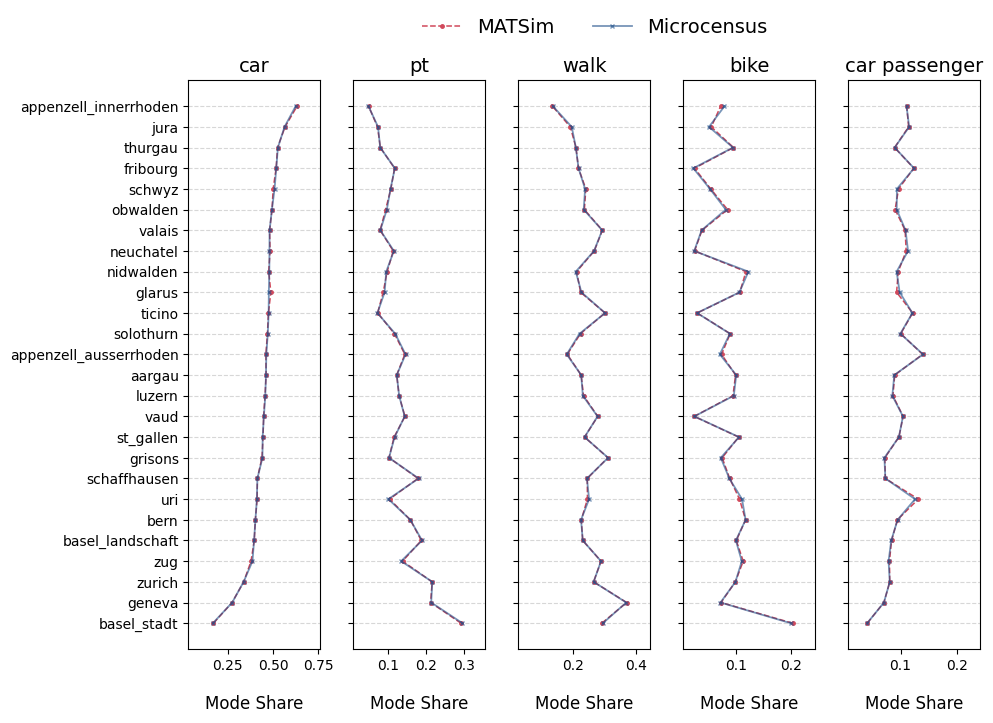}
    \caption{Mode shares by canton: MATSim simulation vs.\ Swiss Microcensus. Cantons are sorted by ascending car share as observed in the Microcensus.}
    \label{fig:mode_shares_canton}
\end{figure}

\autoref{fig:mode_shares_canton} presents mode shares disaggregated at the cantonal level, with cantons sorted in ascending order of car usage. The simulation successfully reproduces the spatial heterogeneity observed in the Microcensus for all cantons and all simulated modes, thereby validating the calibration approach.

\begin{figure}[h!]
    \centering
    \includegraphics[width=0.6\linewidth]{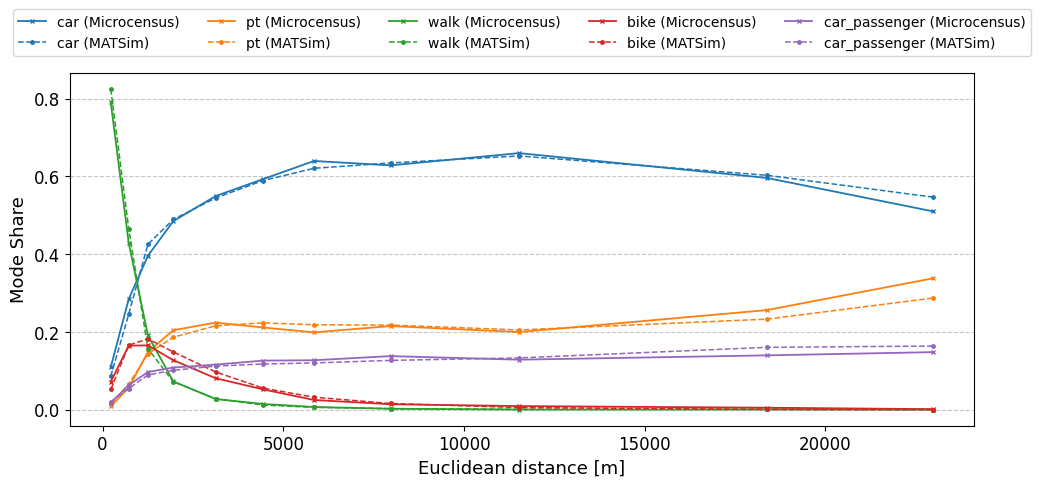}
    \caption{Mode shares by Euclidean distance bin: MATSim simulation vs.\ Swiss Microcensus.}
    \label{fig:mode_shares_distance}
\end{figure}

\autoref{fig:mode_shares_distance} presents simulated mode shares as a function of Euclidean trip distance. The model successfully reproduces the expected distance-dependent behavioral patterns: walking dominates short trips, while public transport and private car usage increase at intermediate distances. Bicycle and car passenger shares also exhibit characteristic profiles that align closely with Microcensus observations. A noticeable difference emerges, however, in the longest distance bin (>23 km), where simulated mode shares deviate from the empirical trend. This discrepancy is likely an artefact of the discrete choice model being trained on 2015 survey data, which predates subsequent infrastructure investments and potential shifts in travel behavior corrected by calibrated ASCs. While this bias could theoretically be reduced by expanding the calibrated parameter space of the mode choice model and applying a black-box optimizer within each MATSim iteration instead of using \autoref{equa:updateAlpha}, as demonstrated by \cite{caldib}, we deliberately refrain from further calibrating the marginal utilities because the choice model is directly estimated from the Microcensus, additional utility calibration would risk overfitting to aggregated distance bins, introduce compensating errors, and compromise the behavioral transferability of the underlying utility specification.

\begin{figure}[h!]
    \centering
    \includegraphics[width=0.6\linewidth]{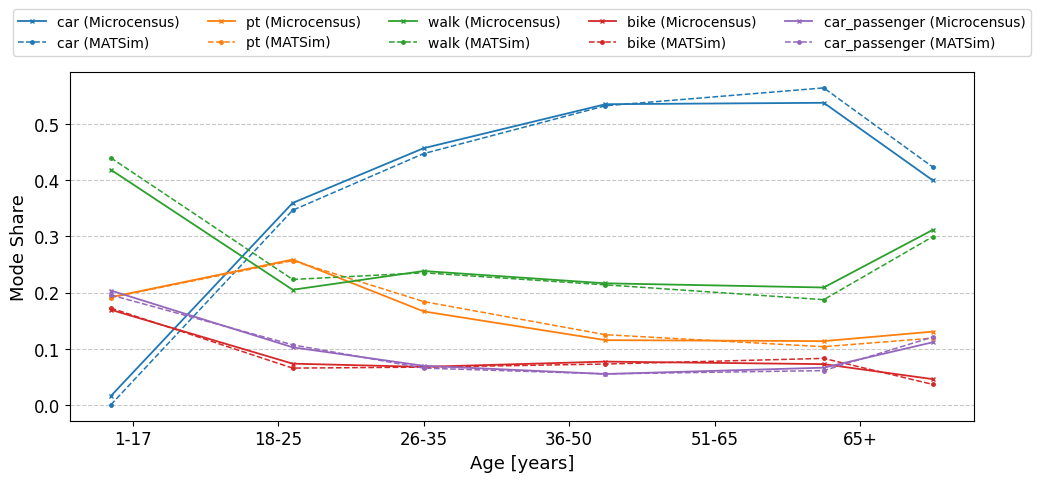}
    \caption{Mode shares by age group: MATSim simulation vs.\ Swiss Microcensus.}
    \label{fig:mode_shares_age}
\end{figure}

\autoref{fig:mode_shares_age} presents mode shares by age group. The model captures the distribution observed in the Microcensus: walk is dominant for the young and elderly, while car use peaks for working-age adults.

\subsection{Travel Times}
\label{subsec:travel_times}

The travel time dataset introduced in~\autoref{sec:calTraveltimes} is employed for validation. All trips in this dataset are routed through the final, congested network state at simulation equilibrium. Prior to analysis, trips exhibiting an absolute difference between simulated and reference route distances exceeding 20\% were excluded. This filtering ensures that travel time comparisons are conducted over geometrically comparable itineraries. Such large discrepancies typically originate from two sources: (i) the route choice model, which minimises travel time but does not penalise distance, monetary cost, or other route attributes; and (ii) known artifacts of the MATSim queue-based traffic dynamics, which can generate disproportionately high travel times on some short links, particularly under low sampling rate, as discussed in \cite{dib2025deep, triebke2023bridging}. Furthermore, trips with access or egress distances greater than 200\,m were removed to mitigate biases arising from departure/arrival link mismatches between the TomTom and MATSim networks as explained in \autoref{sec:calTraveltimes}.

\begin{figure}[h!]
    \centering
    \includegraphics[width=0.35\linewidth]{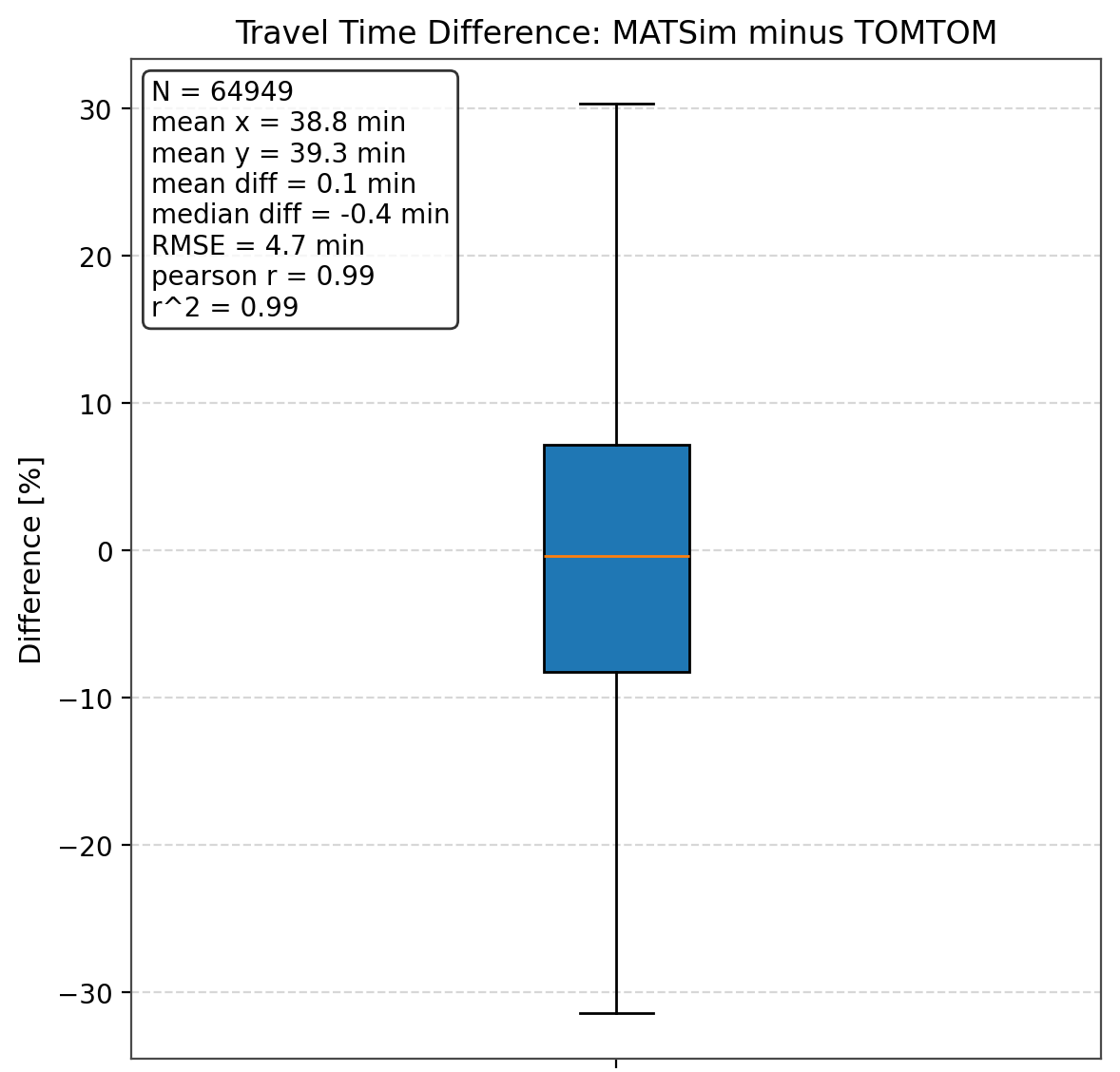}
    \caption{Overall distribution of car travel time differences (MATSim $-$ TomTom) across the full trip sample.}
    \label{fig:tt_boxplot}
\end{figure}

\autoref{fig:tt_boxplot} presents the distribution of travel time differences (MATSim minus TomTom) across the filtered trip sample. The median difference approximates zero, confirming that the network speed parameters were successfully calibrated to reproduce empirical travel times. The interquartile range primarily reflects residual variability attributable to network discretisation and routing model specifications, rather than systematic bias.

\begin{figure}[h!]
    \centering
    \includegraphics[width=0.7\linewidth]{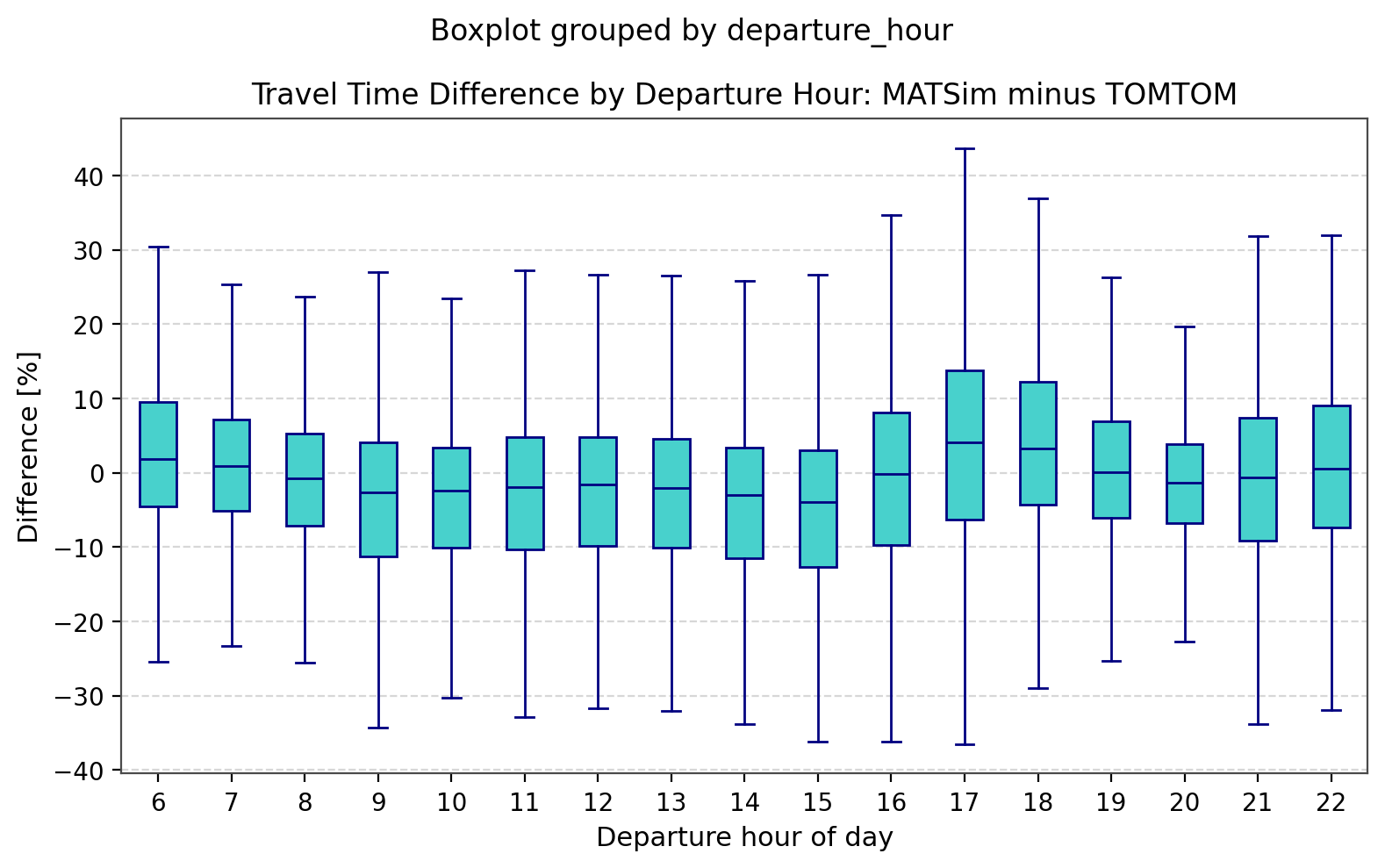}
    \caption{Distribution of car travel time differences (MATSim $-$ TomTom) by departure hour.}
    \label{fig:tt_boxplot_hour}
\end{figure}

\autoref{fig:tt_boxplot_hour} disaggregates travel time differences by departure hour. Across all hours, the distributions remain centered near zero, with symmetric deviations above and below the median, indicating no systematic time-of-day bias in the simulated travel times. The interquartile range widens notably during the evening peak period, particularly around 17:00, consistent with the heightened sensitivity of congested networks to small perturbations in demand, route choice, and capacity constraints.

\subsection{Traffic Counts}
\label{subsec:counts}

As outlined in \autoref{sec:calibration}, the origin--destination matrices in this study are not calibrated against observed traffic volumes; instead, traffic counts inform only the route choice calibration. Consequently, we accept a wider tolerance in volume-level deviations, treating the comparison as a structural validation of the model, assessing the internal consistency between the synthetic population, the network representation, and the traffic assignment procedure.

For validation, we reuse the traffic volume dataset introduced in \autoref{sec:calRouting}. To reduce biases arising from spatial inaccuracies and network inconsistencies, two filtering steps are applied. First, links with inconsistent highway classifications relative to the data source or implausible lane configurations are excluded. Second, count stations with extreme deviations between simulated and observed volumes are removed. Specifically, stations with an underestimation below $-70\%$ or an overestimation above $+200\%$ are discarded, as such discrepancies are more likely to reflect erroneous map matching than deficiencies in the model.

\begin{figure}[h!]
    \centering
    \begin{subfigure}[b]{0.48\linewidth}
        \centering
        \includegraphics[width=\linewidth]{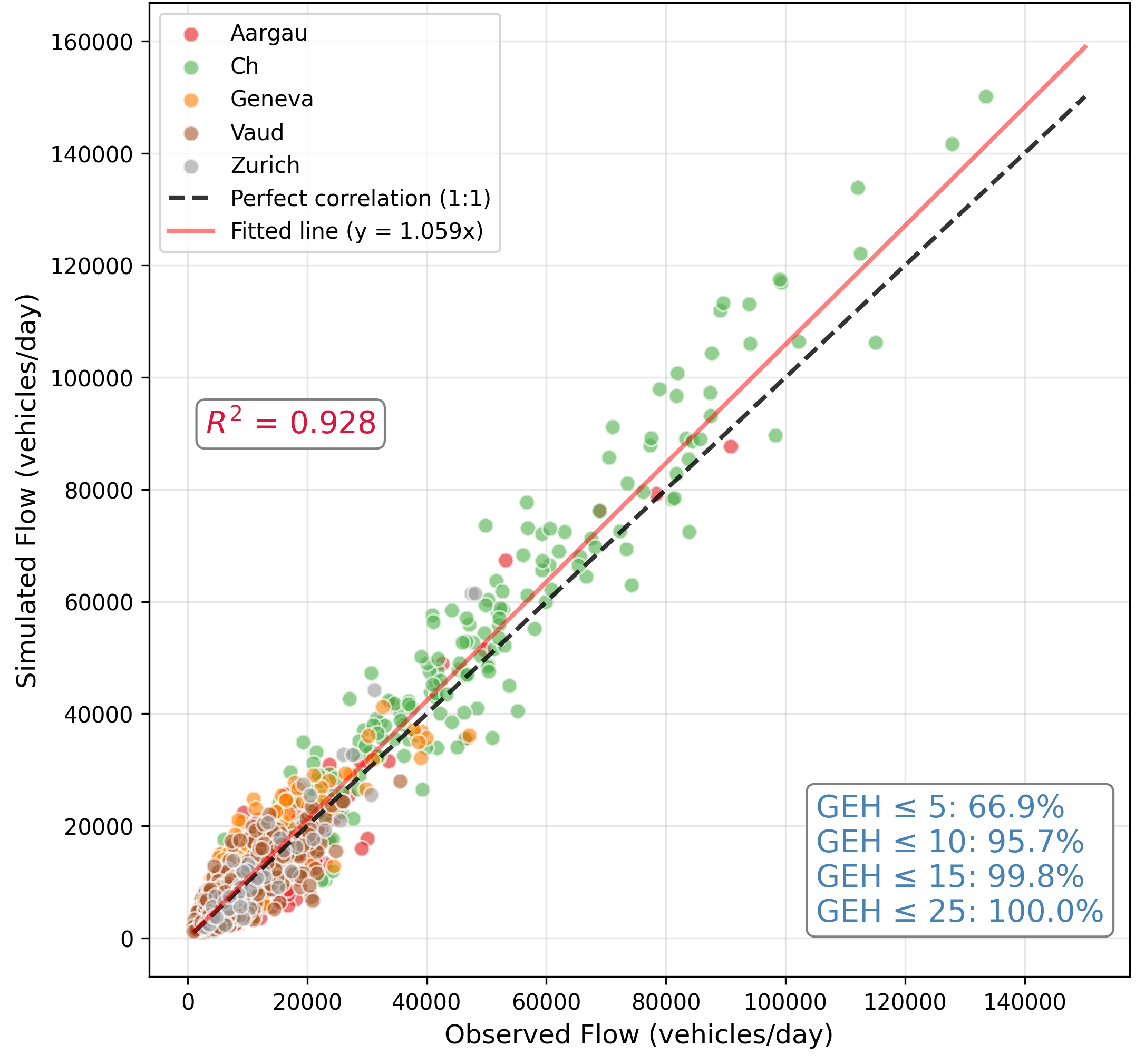}
        \caption{All counts (national roads and some cantonal counts)}
        \label{fig:counts_all}
    \end{subfigure}
    \hfill
    \begin{subfigure}[b]{0.48\linewidth}
        \centering
        \includegraphics[width=\linewidth]{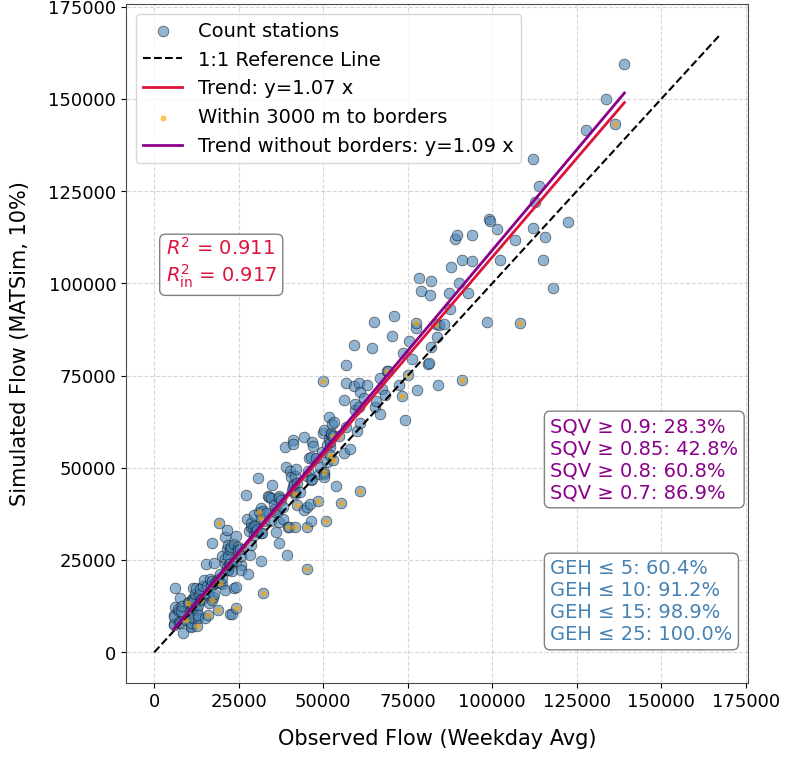}
        \caption{Counts on national roads from \cite{countsHighways}}
        \label{fig:counts_motorway}
    \end{subfigure}
    \caption{Simulated vs.\ observed daily traffic counts. The dashed line indicates the 1:1 diagonal; the solid line shows the fitted regression (no intercept). }
    \label{fig:counts_comparison}
\end{figure}

Simulated daily traffic volumes are derived from a 10\% sample of the synthetic population and scaled by a factor of 10 to approximate full-population equivalents prior to comparison. \autoref{fig:counts_all} presents a scatter plot of simulated versus observed daily volumes across all retained count stations and road categories in the selected cantons. The regression line closely aligns with the 1:1 diagonal, yielding a coefficient of determination $R^2 = 92.8\,\%$. Moreover, the GEH statistic (computed on hourly volumes expressed in vehicles per hour) falls below $10$ for $95\%$ of stations, indicating acceptable aggregate agreement according to standard transport model validation criteria. These results confirm that the model reproduces plausible spatial traffic distributions despite the absence of direct OD matrix calibration.

\autoref{fig:counts_motorway} focuses exclusively on the counts dataset provided by \cite{countsHighways}, containing observations on national roads. These roads carry the highest absolute volumes and are particularly sensitive to long-distance car demand and freight. The simulation reproduces observed volumes well ($R^2 = 91.1\,\%$), with $91\,\%$ of predictions falling within $\mathrm{GEH} < 10$.
%%%%%%%%%%%%%%%%%%%%%%%%%%%%%%%%%%%%%%%%%%%%%%%%%%%%%%%%%%%%%%%%%%%%%%
%
\section*{Acknowledgements}%
%\addcontentsline{toc}{section}{\ackname}%
%
%%%%%%%%%%%%%%%%%%%%%%%%%%%%%%%%%%%%%%%%%%%%%%%%%%%%%%%%%%%%%%%%%%%%%%

This work has been made possible by the funding from the Innosuisse Innovation Project (116.871 IP-SBM) and the close collaboration with our implementation partners, Myriam Bris, Cloe Cortes, Nicola Ortelli and Daniel Reck at Transports publics genevois, Martin Repoux at Transports publics de la région lausannoise and Christopher Tchervenkov at Ville de Lausanne.
\newpage
\nolinenumbers
\bibliography{bib/references}

\newpage
\newpage
\appendix
\section{Mathematical Formulation of Mode Utilities}
\label{appen:utilities_formulation}

\subsection*{A.1 Choice probabilities and estimation objective}

Let $\mathcal{M}=\{car,pt,bike,walk,cp\}$ be the choice set. For trip $i$, the MNL probability of choosing mode $m$ is
\begin{equation}
P_{im}=\frac{a_{im}\exp(V_{im})}{\sum_{k\in\mathcal{M}} a_{ik}\exp(V_{ik})},
\end{equation}
where $a_{im}\in\{0,1\}$ is the availability indicator and $V_{im}$ is systematic utility.

Parameters are estimated by maximizing the weighted log-likelihood
\begin{equation}
\mathcal{L}(\Theta)=\sum_i \tilde{w}_i \log\left(P_{i,m_i}\right),
\qquad
\tilde{w}_i=\frac{N\,w_i}{\sum_j w_j},
\end{equation}
with observed chosen mode $m_i$, original survey weight $w_i$, and sample size $N$.

Availability combines person-level constraints and routing validity. In particular, the implementation removes alternatives outside plausibility bounds (for example: PT with very high transfer burden, car travel time outside $[0.5,300]$ min, bike for long distances, walk for long distances), and keeps only trips with at least two available alternatives, similar to \cite{googleData2018DmcModel}.

\subsection*{A.2 Common interaction terms}

Monetary sensitivity is interacted with Euclidean distance and income:
\begin{equation}
I_i^{cost}=\left(\frac{d_i^{euc}}{d^{ref}}\right)^{\lambda_d}
\left(\frac{y_i}{y^{ref}}\right)^{\lambda_y},
\end{equation}
where $d_i^{euc}$ is the Euclidean trip distance, $y_i$ is the agent's monthly equivalent household income per capita, $d^{ref} = 15$~km, and $y^{ref} = 6,000$~CHF.

A destination density aggregate is defined as
\begin{equation}
D_i=
\beta^{emp}\frac{(E_i)^{0.5}}{200}
+\beta^{pop}\frac{(P_i)^{0.7}}{1000}
+\beta^{comp}\frac{(C_i)^{0.5}}{50},
\end{equation}
where $E_i$, $P_i$, and $C_i$ denote the employment, population, and company counts within a 500 m radius.

\subsection*{A.3 Cost, parking search, and parking price components}

\subsubsection*{A.3.1 Car operating cost}
Following \cite{weis2021surveying}, the car operating cost is estimated as follows:
\begin{equation}
c_i^{car} = d_i^{car} \cdot \min\left(0.3, \, 0.104 + 0.6 \exp\left[-1.2 \left(d_i^{car}\right)^{0.33}\right]\right),
\end{equation}
where $d_i^{car}$ is the travel distance by car in km and $c_i^{car}$ is the total cost in CHF.

\subsubsection*{A.3.2 Parking search time}
The parking search duration in minutes (~$s_i^{park}$~) depends on the destination type:
\begin{equation}
s_i^{park} = 
\begin{cases}
3.0, & \text{Urban core destination},\\
2.5, & \text{Urban destination},\\
1.5, & \text{Suburban destination},\\
0.0, & \text{Rural destination}.
\end{cases}
\end{equation}
For trips ending at home or work, $s_i^{park}$ is assumed to be $0$.

\subsubsection*{A.3.3 Parking duration and price}
The parking duration is derived from the activity performed between trips $i$ and $i+1$. To reflect typical paid hours, only the time spent at the destination between 08:00 and 19:00 is considered. The travel time $t_i^{car}$ is subtracted from this window to obtain the effective charged duration $T_i^{park}$ (in minutes). For the final trip of the day or instances where this calculation yields a non-positive result, $T_i^{park}$ is set to $0$.

The hourly parking rates $r$ (CHF/h) are defined by destination type:
\begin{equation}
r_{urbancore}=1.3, \quad r_{urban}=1.0, \quad r_{suburban}=0.5.
\end{equation}

For non-home destinations where $T_i^{park}$ exceeds 60 minutes, the raw parking cost is calculated as:
\begin{equation}
c_i^{park,raw} = \left( \frac{T_i^{park}}{60} - 1 \right) r_{g_i},
\end{equation}
where $g_i$ represents the destination type. Otherwise, $c_i^{park,raw} = 0$. The final cost is adjusted for work-related subsidies:
\begin{equation}
c_i^{park} = \max \left( \rho_i^{work} c_i^{park,raw}, 0 \right),
\end{equation}
where $\rho_i^{work}$ is a scaling factor for work destinations (currently $\rho^{work}=0$).

\subsubsection*{A.3.4 Public transport monetary cost}
The public transport (PT) fare, $c_i^{pt}$, is determined using the model described in \autoref{sec:pt}, which accounts for trip context and individual subscription status. In cases where detailed fare data is unavailable, the cost is approximated using a fallback distance-based function:
\begin{equation}
c_i^{pt,simple} = \max\left(2.8, \, 2 \left( 0.21 \, d_i^{pt,iv} - 0.00015 \, (d_i^{pt,iv})^2 \right) \right),
\end{equation}
subject to subsequent adjustments for age, subscription type, and daily price caps.

For agents holding a regional subscription, the fare is assumed to be zero if both the origin and destination lie within a radius $R^{pt} = 10$~km of the agent’s home. This heuristic compensates for the lack of explicit spatial coverage data for regional passes. To mitigate potential bias introduced by this assumption, the PT cost is augmented by a distance-dependent correction term in the utility function:
\begin{equation}
c_i^{pt,*} = c_i^{pt} + \beta_{pt}^{dist} \left[ \frac{\max\left(R^{pt} - d_i^{euc}, \, 0\right)}{10} \right]^{\lambda_{pt}^{dist}},
\end{equation}
where $d_i^{euc}$ is the Euclidean trip distance.

\subsection*{A.4 Utility Function Specification}

The utility functions are constructed using a set of socioeconomic, spatial, and trip-specific indicators. For brevity, we define the following sets for destination activities $\mathcal{P}$ and major Swiss cities $\mathcal{C}$:
\begin{align}
    \mathcal{P} &= \{\text{work, home, education, shopping, leisure, other}\}, \\
    \mathcal{C} &= \{\text{Zurich, Geneva, Basel, Lausanne, Luzern, Bern}\}.
\end{align}

\subsubsection*{A.4.1 Socioeconomic and Household Variables}
Individual characteristics are captured by age-related metrics, income levels, and household car availability. We define $\phi_i = \max(age_i - 17, 0)$ as the age offset for adults, while $ret_i$ and $jun_i$ indicate seniors ($\ge 65$) and juniors ($< 16$), respectively. The variable $sex_i$ is a binary indicator (0 for males, 1 for females).

Income effects are captured by $z_i^{low} = \mathbb{1}\{y_i \le \tau^{low}\}$ and $z_i^{high} = \mathbb{1}\{y_i \ge \tau^{high}\}$. Household car competition is represented by the ratio $R_i^{car}$, defined as:
\begin{equation}
    r_i^{car} = \min\left(1, \max\left(0, 1 - \frac{n_i^{cars}}{n_i^{adults}}\right)\right).
\end{equation}
Further indicators include $lic_i$ (driver's license possession) and $hascar_i$ (household owns at least one car).

\subsubsection*{A.4.2 Spatial and Trip Indicators}
The spatial context of the trip is defined by destination types, regional indicators, and public transport (PT) accessibility levels. PT quality is categorized as $\mathcal{Q}_{good} = \{A, B\}$ and $\mathcal{Q}_{medium} = \{C, D\}$. 

The remaining indicator variables $z_i$ are summarized as follows:
\begin{alignat*}{2}
    z_{i,p} &= \mathbb{1}\{\text{activity } p \in \mathcal{P}\}, & z_{i,c} &= \mathbb{1}\{\text{city } c \in \mathcal{C}\}, \\
    z_i^{urban} &= \mathbb{1}\{\text{urban destination}\}, & z_i^{urbancore} &= \mathbb{1}\{\text{urbancore destination}\}, \\
    z_i^{r1, r2} &= \mathbb{1}\{\text{region 1 or 2}\}, & z_i^{originhome} &= \mathbb{1}\{\text{origin is home}\}, \\
    z_i^{short} &= \mathbb{1}\{d_i^{euc} < 1\}, & z_i^{long} &= \mathbb{1}\{13 < d_i^{euc} \}, \\
    z_i^{mediumPT} &= \mathbb{1}\{ovgk_i \in \mathcal{Q}_{medium}\}, & z_i^{goodPT} &= \mathbb{1}\{ovgk_i \in \mathcal{Q}_{good}\}.
\end{alignat*}

Unless otherwise specified, all time variables are expressed in minutes, distances in kilometers, and $n_i^{pt}$ represents the number of transfers in a public transport journey.

\subsection*{A.5 Utility functions}
\subsubsection*{A.5.1 Car (driver)}
\begin{align}
V_{i,car}=
&\;\beta_{car}^{ASC}
+\beta_{car}^{time}\left(\frac{t_i^{car}+s_i^{park}}{10}\right)^{\lambda_{car}^{time}}
+\beta^{cost}\left(c_i^{car}+c_i^{park}\right)I_i^{cost} \nonumber\\
&+\sum_{p\in\mathcal{P}}\beta_{car,p}^{purpose}z_{i,p}
+\beta_{car}^{urban}z_i^{urban}
+\beta_{car}^{urbancore}z_i^{urbancore}
+\beta_{car}^{sex}sex_i
+\beta_{car}^{age}\phi_i \nonumber\\
&+\beta_{car}^{ret}ret_i
+\beta_{car}^{jun}jun_i
+\beta_{car}^{own}r_i^{car}
+\beta_{car}^{low}z_i^{low}
+\beta_{car}^{high}z_i^{high}
+\beta_{car}^{r1}z_i^{r1}
+\beta_{car}^{r2}z_i^{r2} \nonumber\\
&+\beta_{car}^{originhome}z_i^{originhome}
+\beta_{car}^{short}z_i^{short}
+\beta_{car}^{long}z_i^{long}
+\beta_{car}^{den}D_i
+\sum_{c\in\mathcal{C}}\beta_{car,c}^{city}z_{i,c}.
\end{align}

\subsubsection*{A.5.2 Public transport}
\begin{align}
V_{i,pt}=
&\;\beta_{pt}^{ASC}
+\beta_{pt}^{ae}\left(\frac{t_i^{pt,ae}}{10}\right)^{\lambda_{pt}^{ae}}
+\beta_{pt}^{iv}\left(\frac{t_i^{pt,iv}}{10}\right)^{\lambda_{pt}^{iv}}
+\beta_{pt}^{tr}\left(\frac{t_i^{pt,tr}}{10}\right)^{\lambda_{pt}^{tr}} \nonumber\\
&+\beta_{pt}^{sw}\left(n_i^{pt}\right)^{\lambda_{pt}^{sw}}
+\beta^{cost}c_i^{pt,*}I_i^{cost}
+\beta_{pt}^{sex}sex_i
+\beta_{pt}^{age}\phi_i
+\beta_{pt}^{ret}ret_i
+\beta_{pt}^{jun}jun_i \nonumber\\
&+\beta_{pt}^{low}z_i^{low}
+\beta_{pt}^{high}z_i^{high}
+\sum_{p\in\mathcal{P}}\beta_{pt,p}^{purpose}z_{i,p}
+\beta_{pt}^{urban}z_i^{urban}
+\beta_{pt}^{urbancore}z_i^{urbancore} \nonumber\\
&+\beta_{pt}^{r1}z_i^{r1}
+\beta_{pt}^{r2}z_i^{r2}
+\beta_{pt}^{originhome}z_i^{originhome}
+\beta_{pt}^{short}z_i^{short}
+\beta_{pt}^{long}z_i^{long} \nonumber\\
&+\beta_{pt}^{good}z_i^{goodPT}
+\beta_{pt}^{medium}z_i^{mediumPT}
+\beta_{pt}^{destgood}z_i^{destGoodPT}
+\beta_{pt}^{destmedium}z_i^{destMediumPT}
+\beta_{pt}^{den}D_i.
\end{align}

\subsubsection*{A.5.3 Bike}
\begin{align}
V_{i,bike}=
&\;\beta_{bike}^{ASC}
+\beta_{bike}^{time}\left(\frac{t_i^{bike}}{10}\right)^{\lambda_{bike}}
+\beta_{bike}^{age}\phi_i
+\beta_{bike}^{sex}sex_i
+\beta_{bike}^{ret}ret_i
+\beta_{bike}^{jun}jun_i \nonumber\\
&+\beta_{bike}^{low}z_i^{low}
+\beta_{bike}^{high}z_i^{high}
+\sum_{p\in\mathcal{P}}\beta_{bike,p}^{purpose}z_{i,p}
+\beta_{bike}^{urban}z_i^{urban}
+\beta_{bike}^{urbancore}z_i^{urbancore} \nonumber\\
&+\beta_{bike}^{r1}z_i^{r1}
+\beta_{bike}^{r2}z_i^{r2}
+\beta_{bike}^{originhome}z_i^{originhome}
+\beta_{bike}^{short}z_i^{short}
+\beta_{bike}^{long}z_i^{long}
+\beta_{bike}^{den}D_i.
\end{align}

\subsubsection*{A.5.4 Walk}
\begin{align}
V_{i,walk}=
&\;\beta_{walk}^{ASC}
+\beta_{walk}^{time}\left(\frac{t_i^{walk}}{10}\right)^{\lambda_{walk}}
+\beta_{walk}^{age}\phi_i
+\beta_{walk}^{sex}sex_i
+\beta_{walk}^{ret}ret_i
+\beta_{walk}^{jun}jun_i \nonumber\\
&+\beta_{walk}^{low}z_i^{low}
+\beta_{walk}^{high}z_i^{high}
+\sum_{p\in\mathcal{P}}\beta_{walk,p}^{purpose}z_{i,p}
+\beta_{walk}^{urban}z_i^{urban}
+\beta_{walk}^{urbancore}z_i^{urbancore} \nonumber\\
&+\beta_{walk}^{r1}z_i^{r1}
+\beta_{walk}^{r2}z_i^{r2}
+\beta_{walk}^{originhome}z_i^{originhome}
+\beta_{walk}^{short}z_i^{short}
+\beta_{walk}^{long}z_i^{long}
+\beta_{walk}^{den}D_i.
\end{align}

\subsubsection*{A.5.5 Car passenger}
\begin{align}
V_{i,cp}=
&\;\beta_{cp}^{ASC}
+\beta_{cp}^{time}\left(\frac{t_i^{cp}}{10}\right)^{\lambda_{cp}^{time}}
+\beta_{cp}^{dist}\max\left(0,\frac{d_i^{cp}-50}{10}\right)
+\beta_{cp}^{lic}lic_i
+\beta_{cp}^{age}\phi_i
+\beta_{cp}^{sex}sex_i \nonumber\\
&+\beta_{cp}^{ret}ret_i
+\beta_{cp}^{jun}jun_i
+\beta_{cp}^{low}z_i^{low}
+\beta_{cp}^{high}z_i^{high}
+\sum_{p\in\mathcal{P}}\beta_{cp,p}^{purpose}z_{i,p}
+\beta_{cp}^{urban}z_i^{urban}
+\beta_{cp}^{urbancore}z_i^{urbancore} \nonumber\\
&+\beta_{cp}^{r1}z_i^{r1}
+\beta_{cp}^{r2}z_i^{r2}
+\beta_{cp}^{short}z_i^{short}
+\beta_{cp}^{long}z_i^{long}
+\beta_{cp}^{originhome}z_i^{originhome} \nonumber\\
&+\beta_{cp}^{own}r_i^{car}
+\beta_{cp}^{hascar}hascar_i
+\beta_{cp}^{den}D_i.
\end{align}

The PT ASC is fixed to zero ($\beta_{pt}^{ASC}=0$) for identification, and selected baseline/non-significant terms are fixed during estimation.

\end{document}